\documentclass[aps,prd,twocolumn,superscriptaddress,nofootinbib,floatfix]{revtex4-2}

\usepackage[utf8]{inputenc}
\usepackage[T1]{fontenc}

\usepackage{amsmath,amssymb,bm}
\usepackage{graphicx}
\usepackage[dvipsnames]{xcolor}
\usepackage{algorithm}
\usepackage{algpseudocode}
\makeatletter\edef\ftype@algorithm{\the\numexpr\value{float@type}/2\relax}\makeatother
\algrenewcommand\algorithmicrequire{\textbf{Input:}}
\algrenewcommand\algorithmicensure{\textbf{Output:}}
\usepackage{hyperref}
\hypersetup{colorlinks=true,linkcolor=blue,citecolor=blue,urlcolor=blue}
\usepackage{orcidlink}
\usepackage{xcolor}
\usepackage{enumitem}
\newcommand{\figfile}[2]{\IfFileExists{#2}{\includegraphics[width=#1]{#2}}{\fbox{\parbox[c][3cm][c]{0.9#1}{\centering\texttt{\detokenize{#2}}\\[2pt](figure to be produced)}}}}

\newcommand{\Like}{\mathcal{L}}
\newcommand{\nsteps}{n_{\rm steps}}
\newcommand{\cross}{c_{\rm r}}
\newcommand{\pjump}{p_{\rm jump}}
\newcommand{\bu}{\mathbf{u}}
\newcommand{\DJS}{D_{\rm JS}}
\newcommand{\DJSref}{D_{\rm JS}^{\rm ref}}
\newcommand{\nacc}{n_{\rm acc}}
\newcommand{\nestde}{\texorpdfstring{\mbox{NS-ADE}}{NS-ADE}} 
\newcommand{\nestdecode}{\href{https://github.com/Mauropieroni/NestDE}{\texttt{NestDE}}} 

\begin{document}

\title{Batched nested sampling with adaptive differential-evolution moves}

\author{James Alvey\,\orcidlink{0000-0003-2020-0803}}
\email{jbga2@cam.ac.uk}
\affiliation{Institute of Astronomy, University of Cambridge, Madingley Road, Cambridge CB3 0HA, United Kingdom}
\affiliation{Kavli Institute for Cosmology Cambridge, Madingley Road, Cambridge CB3 0HA, United Kingdom}

\author{Chiara Cecchini\,\orcidlink{0000-0001-8077-4441}}
\email{chiara.cecchini@csic.es}
\affiliation{Instituto de Estructura de la Materia (IEM), CSIC, Serrano 121, 28006 Madrid, Spain}

\author{Mauro Pieroni\,\orcidlink{0000-0003-0665-266X}}
\email{mauro.pieroni@csic.es}
\affiliation{Instituto de Estructura de la Materia (IEM), CSIC, Serrano 121, 28006 Madrid, Spain}

\begin{abstract}
\noindent Nested sampling (NS) yields the Bayesian evidence and posterior distribution in a single run. Most of its cost lies in drawing new points above a rising likelihood threshold. Building on differential-evolution (DE) kernels already proposed in the literature, we present \nestde, a gradient-free nested sampler relying on adaptive DE (ADE) moves, naturally following the shape of the live points and adapting their step size and the number of updated coordinates during the run. The public \texttt{JAX}-based package \nestdecode\ implements this strategy. By evolving live points in parallel, with one likelihood call per step, \nestde\ achieves a high GPU evaluation rate. The adaptive part of the algorithm also improves the overall efficiency as far as the total number of evaluations is concerned. On benchmarks with known solutions and of different complexity, we verified that NS-ADE recovers the evidence and posterior in up to 100-dimensional setups with accuracy and performance competitive with other publicly available samplers.
Finally, we demonstrate the effectiveness of NS-ADE for gravitational-wave data analysis by applying it to GW150914.
\end{abstract}

\maketitle
\tableofcontents

\section{Introduction}
\label{sec:intro}
\noindent Extracting physical information from experimental data often amounts to constraining the parameters $\theta$ of a theoretical model. A Bayesian formulation of this problem combines prior information, encoded in a distribution $\pi(\theta)$, with the likelihood $\Like(\mathcal{D}|\theta)$ of the data to obtain the posterior distribution through Bayes' theorem~\cite{Bayes:1763},
\begin{equation}
P(\theta|\mathcal{D})=\frac{\Like(\mathcal{D}|\theta)\,\pi(\theta)}{Z(\mathcal{D})}\,,\,\,\,
Z(\mathcal{D})\equiv\int\Like(\mathcal{D}|\theta)\pi(\theta){\rm d}\theta\,,
\label{eq:bayes}
\end{equation}
where $Z(\mathcal{D})$ is the Bayesian evidence. The posterior describes the constraints on the model parameters, while the evidence measures how well the model predicts the data and is therefore central to model comparison. The evidence ratio between two models, known as the Bayes factor, quantifies how strongly the data favour one model over the other~\cite{Trotta:2008qt}.

The posterior can be explored with many sampling algorithms. Among the most widely used are Markov-chain Monte Carlo (MCMC) methods~\cite{Metropolis:1953am,Hastings:1970aa,Sharma:2017wfu}, implemented both in general-purpose codes~\cite{Foreman-Mackey:2012any,NumPyro:2019,Cabezas:2024ptd} and in tools tailored to specific fields, such as cosmology~\cite{Lewis:2002ah,Torrado:2020dgo} and gravitational-wave astronomy~\cite{Ashton:2018jfp}. Like many other samplers, MCMC targets the posterior alone: the evidence is not a byproduct of the run and must be estimated separately, for example, with harmonic-mean estimators~\cite{Newton1994ApproximateBW,mcewen2023}. MCMC methods can also struggle with strongly multimodal posteriors, unless tempering techniques are used, such as parallel tempering~\cite{Swendsen:1986vqb,Geyer:1991,Earl:2005wvh} or tempered transitions~\cite{Neal:1996}.

Nested sampling (NS)~\cite{Skilling:2004pqw,Skilling:2006gxv} offers an alternative that yields both the evidence and the posterior in a single run. It recasts the multidimensional evidence integral as a one-dimensional integral over the prior volume enclosed by constant likelihood contours. The volume is estimated statistically from a population of points progressively shrinking towards higher likelihood (see Refs.~\cite{Ashton:2022grj,Buchner:2021kpm} for reviews). NS is now widely used in cosmology, astroparticle physics and gravitational-wave astronomy, with established implementations such as \texttt{MultiNest}~\cite{Feroz:2007kg,Feroz:2008xx}, \texttt{PolyChord}~\cite{Handley:2015fda,Handley:2015vkr}, \texttt{dynesty}~\cite{Speagle:2019ivv} and \texttt{UltraNest}~\cite{Buchner:2021cql}.

The main computational bottleneck in NS is drawing new points from the prior subject to the current likelihood threshold. Region-based methods~\cite{Feroz:2007kg,Feroz:2008xx,Buchner:2014qmx,Lange:2023ydq} enclose the live points in simple geometric regions and draw new points from them. They are efficient in low dimensions but become less effective as the dimensionality grows. Markov-chain methods instead evolve an existing live point through a short chain that only accepts positions above the threshold, using moves such as slice sampling~\cite{Handley:2015fda,Handley:2015vkr} or random walks~\cite{Speagle:2019ivv,Buchner:2021cql}. These methods scale better to higher dimensions, but typically require many likelihood evaluations per new point. Their efficiency also depends on choosing moves suited to the geometry of the constrained region, which changes as the threshold rises. Differential-evolution (DE) moves~\cite{Storn:1997uea,terBraak:2006} address this challenge naturally: they displace a point along the difference between two other points in the population, so that the proposals inherit the scale and orientation of the population. 
For this reason, several nested samplers already use DE moves. In gravitational-wave astronomy, they are among the proposals of \texttt{LALInferenceNest}~\cite{Veitch:2009hd,Veitch:2014wba} and form the basis of the acceptance walk of \texttt{bilby}~\cite{Ashton:2018jfp,Romero-Shaw:2020owr}. More generally, \texttt{UltraNest}~\cite{Buchner:2021cql} can propose moves along the difference of two live points, which a systematic comparison found to be among the most efficient choices~\cite{Buchner:2022ssn}.

Standard NS nevertheless remains sequential: each new point must be generated before the next iteration can begin. Recent vectorised formulations address this limitation by replacing several live points at each iteration and evolving the corresponding new points together~\cite{Albert:2020jaxns,Yallup:2026wnr,Prathaban:2025qgg,Yallup:2026nqc}.
This reduces the number of sequential iterations and allows likelihood evaluations to exploit parallel hardware such as GPUs.
Sequential Monte Carlo (SMC) samplers~\cite{DelMoral:2006}, which move a population of particles through a sequence of distributions bridging the prior and the posterior, also estimate the evidence and are naturally batched; examples include \texttt{pocoMC}~\cite{Karamanis:2022pmc,Karamanis:2022pocomc}, which preconditions its moves with a normalising flow, and the SMC samplers of \texttt{blackjax}~\cite{Cabezas:2024ptd}.

In this paper, we present nested sampling with adaptive DE moves (\nestde), a general-purpose sampler that pairs batched replacement with an inner kernel designed for it. Like the batched samplers above, and in particular the GPU version of the acceptance walk of \texttt{bilby}~\cite{Prathaban:2025qgg}, \nestde\ replaces many live points per iteration with the same prior-volume bookkeeping~\cite{Henderson:2014,Yallup:2026wnr,Prathaban:2025qgg}. Each new point is then evolved through a short Markov chain whose DE proposals are built from the surviving live points. What is new in \nestde\ is how this chain is built (see Appendix~\ref{app:aw} for a comparison with the acceptance walk):
\begin{itemize}
\item \textit{Adaptive proposals.} During the run, \nestde\ tunes the step scale and the fraction of coordinates that move, favouring the combinations whose accepted moves travel furthest, and takes a fixed number of steps per new point (Sec.~\ref{sec:adaptive}).
\item \textit{Independent starting points and donors.} \nestde\ splits the survivors 
into two halves, which provide the starting points of the chains and the donors of the DE moves, respectively. Each starting point is then independent of the donors, so that the chains preserve the constrained prior at every step, however short the walk (Sec.~\ref{sec:iteration}).
\item \textit{Optional moves for structured targets.} Jumps between clusters of survivors redistribute points among separated modes, with an acceptance rule that keeps them exact for any clustering; Gibbs blocking updates nearly independent groups of parameters one at a time (Sec.~\ref{sec:optional}).
\end{itemize}
The adaptive proposals matter most in practice: by moving a few coordinates at a time, at a scale tuned on the accepted moves, \nestde\ keeps the proposals long and likely to be accepted, decorrelating the new points with fewer likelihood evaluations. As in the other batched samplers, each step is a single operation on the $K\times d$ array of moving points followed by one batched likelihood evaluation, so that the algorithm maps naturally onto GPUs.
\nestde\ is also gradient-free: it uses only likelihood values and therefore does not require a differentiable likelihood.
We provide a public implementation in \texttt{JAX}~\cite{jax2018github}, \nestdecode, which runs on both CPUs and GPUs.\footnote{Implementations tailored to a specific likelihood and hardware can be faster still: a CUDA implementation of \nestde\ for gravitational-wave inference with LIGO--Virgo--KAGRA data is presented in Ref.~\cite{LVKcompanion}.}

We assess the performance of \nestde\ on a broad set of benchmark problems with known evidence and posterior distributions, including strongly correlated, multimodal and curved targets, and apply it, as a physical example, to the gravitational-wave event GW150914 (Sec.~\ref{sec:gw}).
We compare it with state-of-the-art samplers, all run with the same number of live points and stopping criterion, each with its recommended settings; the two GPU samplers closest to \nestde\ are also compared with it at matched numbers of likelihood evaluations per new point.
Unless stated otherwise, \nestde\ uses the same default settings on all benchmarks, without problem-specific tuning.
At equal cost, \nestde\ recovers the evidence of high-dimensional correlated targets on which the other GPU samplers are biased, and it performs comparably to the acceptance walk on low-dimensional multimodal and curved targets.
Since cost is measured by the number of likelihood evaluations, these differences come from the algorithms rather than from their implementations. \nestde\ also combines a high likelihood-evaluation rate on GPUs with few evaluations for a given accuracy. 
The other samplers can of course be tuned, or parallelised, for specific problems; their settings are listed in Appendix~\ref{app:comparison}, and the scripts used to run them are available with the code.

The paper is organised as follows. Section~\ref{sec:ns} reviews NS and the bookkeeping required for batch replacement. Section~\ref{sec:de} introduces adaptive DE moves and the \nestde\ algorithm, including its implementation. Section~\ref{sec:benchmarks} presents the benchmark tests and comparison with other samplers; Sec.~\ref{sec:gw} applies \nestde\ to the gravitational-wave event GW150914, and Sec.~\ref{sec:conclusions} summarises our results.

\section{Nested sampling}
\label{sec:ns}

\subsection{Evidence, prior volume, and base algorithm}
\label{sec:algorithm}

\noindent  Consider a model with $d$ parameters $\bu$ and a uniform prior on the unit hypercube, $\bu\in[0,1]^d$.\footnote{Any prior can be brought to this form through a suitable transformation of the parameters, $\theta(\bu)$, as is standard in NS~\cite{Feroz:2008xx,Buchner:2021kpm}.} Dropping the dependence on the data, the evidence and posterior are
\begin{equation}
Z=\int_{[0,1]^d}\Like(\bu)\,{\rm d}\bu\,,\qquad P(\bu)=\frac{\Like(\bu)}{Z}\,.
\label{eq:evidence}
\end{equation}
The prior volume enclosed by the iso-likelihood contour $\Like(\bu)=\lambda$ is
\begin{equation}
X(\lambda)=\int_{\Like(\bu)>\lambda}{\rm d}\bu\,,
\label{eq:volume}
\end{equation}
where the integral extends over the regions of the hypercube in which the likelihood exceeds $\lambda$. As $\lambda$ increases, $X$ decreases from $1$, corresponding to the whole prior, to $0$ at the maximum likelihood. We can therefore invert this relation and express the likelihood as a decreasing function of the prior volume, $\Like(X)$, so that the evidence becomes the one-dimensional integral
\begin{equation}
Z=\int_0^1\Like(X)\,{\rm d}X\,.
\label{eq:evidence1d}
\end{equation}
For a decreasing sequence of volumes, $0<X_M<\dots<X_1<X_0=1$, with corresponding likelihoods $\Like_i=\Like(X_i)$, the evidence can be approximated by the quadrature~\cite{Feroz:2007kg}
\begin{equation}
Z\simeq\sum_{i=1}^{M}\Like_i\,w_i\,,\qquad w_i=X_{i-1}-X_i\,.
\label{eq:quadrature}
\end{equation}

\begin{figure}[t]
\centering
\figfile{\columnwidth}{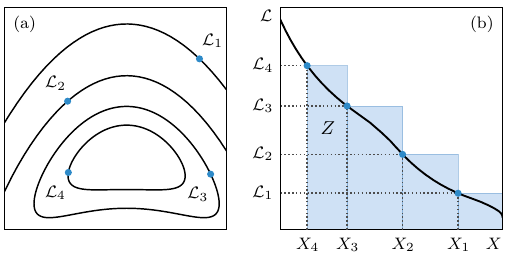}
\caption{Nested sampling for a two-dimensional likelihood. (a) Nested iso-likelihood contours and dead points removed in order of increasing likelihood. (b) The corresponding $\Like(X)$, with the shaded strips illustrating the quadrature that approximates the area under the curve, i.e., the evidence.}
\label{fig:ns}
\end{figure}

\noindent NS starts by drawing $N$ \emph{live} points from the prior~\cite{Skilling:2004pqw,Skilling:2006gxv}. At iteration $i$, the point with the lowest likelihood, $\Like_i$, is removed and stored as a \emph{dead} point, then replaced by a new point drawn from the prior subject to $\Like>\Like_i$. The live points thus occupy nested regions of progressively higher likelihood, as illustrated in Fig.~\ref{fig:ns}(a).

The prior volume enclosed by the contour $\Like=\Like_i$ is a random variable,
\begin{equation}
X_i=t_i\,X_{i-1}\,,\qquad X_0=1\,,
\label{eq:shrinkage}
\end{equation}
where $t_i$ is the largest of $N$ independent draws from a uniform distribution on $[0,1]$, with probability density $p(t)=N\,t^{N-1}$~\cite{Skilling:2006gxv,Feroz:2007kg}. The true volumes are unknown, but $\ln X$ decreases on average by $1/N$ at each iteration, which motivates the approximation $X_i=e^{-i/N}$. The resulting uncertainty on $Z$ is dominated by fluctuations in $t_i$, rather than by the quadrature discretisation, and can be estimated by repeating the quadrature for independent draws of $t_i$~\cite{Skilling:2006gxv,Keeton:2011}.

Sampling continues until the evidence converges to a given tolerance. Specifically, we stop when $\ln(Z+Z_{\rm live})-\ln Z<\Delta_{\ln Z}$, with $\Delta_{\ln Z}=0.1$, where $Z_{\rm live}=\bar\Like\,X_i$ estimates the evidence still contained in the live points from their mean likelihood $\bar\Like$~\cite{Keeton:2011,Handley:2015fda}. The remaining live points are then added to the dead points.

Each dead point is assigned the weight
\begin{equation}
p_i=\frac{\Like_i\,w_i}{Z}\,,
\label{eq:weights}
\end{equation}
corresponding to the fraction of the evidence contributed by its shell. The weighted dead points form a sample of the posterior~\cite{Skilling:2006gxv,Feroz:2007kg,Higson:2018sampling}; equally weighted samples can be obtained by resampling according to $p_i$.

As discussed in the Introduction, the main computational challenge of NS is generating new points from the likelihood-constrained prior~\cite{Ashton:2022grj}. This step, known as the \emph{inner kernel}, largely determines the efficiency and robustness of the sampler~\cite{Buchner:2021kpm}. In particular, the standard NS error estimate assumes that each new point is an independent draw from the constrained prior. Correlations with existing points can therefore bias the evidence by more than its estimated error bar~\cite{Higson:2018cqj,Fowlie:2020mzs}. In \nestde, the inner kernel consists of DE moves, described in Sec.~\ref{sec:de}.

\subsection{Replacing many points per iteration}
\label{sec:batch}

\noindent Replacing one point per iteration makes standard NS intrinsically sequential. \nestde\ instead removes the $K$ points with the lowest likelihood at once and replaces them with $K$ new points drawn above the largest of the removed likelihoods. Volume bookkeeping remains exact~\cite{Henderson:2014,Higson:2018cwj,Yallup:2026wnr,Prathaban:2025qgg}: since all live points were drawn above the previous threshold, the $K$ removed points are the lowest among $N$ points uniformly distributed in the current volume. The $j$-th removed point ($j=1,\dots,K$) is therefore the lowest among the $n_j=N-j+1$ remaining points. Consequently, each removal has the same shrinkage statistics as a standard NS step with $n_j$ live points,
\begin{equation}
\langle\ln X_j\rangle=\langle\ln X_{j-1}\rangle-\frac{1}{n_j}\,,\qquad n_j=N-j+1\,.
\label{eq:nj}
\end{equation}
The evidence and its uncertainty are computed as above, with $N$ replaced by $n_j$. At the end of the run, the remaining live points are removed in a final batch, with $n_j=N,N-1,\dots,1$.

Summing Eq.~\eqref{eq:nj} over one iteration gives the average decrease in $\ln X$~\cite{Prathaban:2025qgg},
\begin{equation}
\sum_{j=1}^{K}\frac{1}{N-j+1}\simeq\ln\frac{N}{N-K}\,.
\label{eq:periteration}
\end{equation}
For $K=N/2$, the prior volume is approximately halved at each iteration. The bulk of the posterior lies at $\ln X\simeq-D_{\rm KL}$~\cite{Skilling:2006gxv,Feroz:2007kg,Higson:2018sampling}, where
\begin{equation}
D_{\rm KL}=\int P(\bu)\,\ln\frac{P(\bu)}{\pi(\bu)}\,{\rm d}\bu=\int P(\bu)\,\ln P(\bu)\,{\rm d}\bu
\label{eq:information}
\end{equation}
is the Kullback--Leibler (KL) divergence of the posterior from the prior, which quantifies the information gained from the data~\cite{Skilling:2006gxv}; the second form holds for the uniform prior on the hypercube, $\pi(\bu)=1$. Reaching this region takes approximately $D_{\rm KL}/\ln[N/(N-K)]$ iterations, or $D_{\rm KL}/\ln2$ for $K=N/2$, compared with $N D_{\rm KL}$ iterations in standard NS~\cite{Skilling:2006gxv,Ashton:2022grj}.

We use $K=N/2$ by default as a compromise between speed and accuracy. Smaller values of $K/N$ increase the run time (by a factor of 1.5 for $K/N=1/4$), while reducing the error bar of $\ln Z$ by only about 10\%. Larger values, on the other hand, widen the error bar (by 20\% for $K/N=3/4$) and lose accuracy unless more steps are taken (Sec.~\ref{sec:beyond}).

Since the number of live points enters the shrinkage statistics only through $n_j$, independent runs can also be combined into a single run with more live points by recomputing $n_j$ from the union of their dead points~\cite{Skilling:2006gxv,Higson:2018sampling,Higson:2018cwj}.

\section{Adaptive differential-evolution moves}
\label{sec:de}

\subsection{Differential evolution}
\label{sec:de_basics}

\noindent DE was introduced as a population-based optimisation algorithm~\cite{Storn:1997uea}. Its basic move displaces a point $\mathbf{x}$ along the difference between two other members of the population,
\begin{equation}
\mathbf{x}'=\mathbf{x}+\gamma\,(\mathbf{x}_a-\mathbf{x}_b)\,,
\label{eq:de_basic}
\end{equation}
where $\gamma$ controls the step size. 
The key property of DE moves is that they automatically adapt to the shape of the population. If $\mathbf{x}_a$ and $\mathbf{x}_b$ are independent draws from a distribution with zero mean and covariance $\Sigma$, their difference has zero mean and covariance
\begin{equation}
{\rm Cov}(\mathbf{x}_a-\mathbf{x}_b)={\rm Cov}(\mathbf{x}_a)+{\rm Cov}(\mathbf{x}_b)=2\,\Sigma\,,
\label{eq:de_cov}
\end{equation}
since the cross terms vanish for independent points. 
The resulting steps are therefore longer along directions in which the population is broad and shorter along those in which it is narrow. When the population follows the target distribution, the proposals inherit its covariance structure and continue to adapt as the population evolves, without the covariance ever being computed.
For a Gaussian target in $d$ dimensions, the most efficient random-walk proposal has covariance $(2.38^2/d)\,\Sigma$~\cite{Roberts:1997}. Equation~\eqref{eq:de_cov} reproduces this scaling for $\gamma\simeq2.38/\sqrt{2d}$~\cite{terBraak:2006}, where the factor of 2 compensates for the doubling of the covariance. This property has made DE moves a standard ingredient of population-based MCMC~\cite{terBraak:2006,terBraak:2008,Vrugt:2009}, and the same idea underlies affine-invariant ensemble samplers~\cite{Goodman:2010dyf,Foreman-Mackey:2012any}.
Ensemble moves are nevertheless known to struggle in high dimensions~\cite{Huijser:2015}: like a random walk, moves along the difference of two points need a step size that decreases as $d^{-1/2}$, so that the number of steps required to decorrelate a point grows at least linearly with $d$~\cite{Roberts:1997,Chen:2025}. \nestde\ therefore takes a number of steps proportional to $d$ (Sec.~\ref{sec:default_sett}) and adapts the step size and the number of coordinates that move (Sec.~\ref{sec:adaptive}).

\begin{figure}[t]
\centering
\includegraphics[width=\columnwidth]{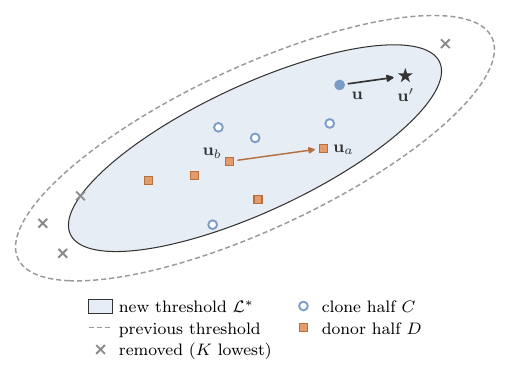}
\caption{One iteration of \nestde\ on a two-dimensional correlated Gaussian likelihood. The $K$ lowest live points are removed (crosses) and the highest of them sets the new threshold $\Like^*$ (ellipse); the survivors are split into clones (circles) and donors (squares). A copy of the clone $\bu$ moves by $\gamma(\bu_a-\bu_b)$ (black arrow), parallel to the difference of two donors (orange arrow), to $\bu'$ (star), which is accepted since it lies above $\Like^*$.}
\label{fig:de}
\end{figure}

\subsection{The \nestde\ iteration}
\label{sec:iteration}

\noindent In NS, each new point must be drawn from the uniform distribution restricted to the region $\Like(\bu)>\Like^*$, where $\Like^*$ is the current likelihood threshold. Ideally, the survivors of an iteration follow this same distribution, so they provide both the starting points of the new chains and the population from which the DE differences are drawn.

\begin{algorithm}[t]
\caption{One iteration of \nestde.}
\label{alg:nestde}
\begin{algorithmic}[1]
\Require live points $\{\bu_i,\Like_i\}_{i=1}^{N}$, sorted by $\Like$; batch size $K$; steps $\nsteps$; probabilities $p_c$
\Ensure $K$ dead points; new live points and $p_c$
\State Store $\bu_1,\dots,\bu_K$ as dead points, with $n_j=N-j+1$
\State $\Like^*\gets\Like_K$
\State Split the survivors randomly into halves $C$ and $D$
\For{$k=1,\dots,K$ \textbf{in parallel}}
\State $\mathbf{v}_k\gets$ a random point of $C$
\EndFor
\For{$s=1,\dots,\nsteps$}
\For{$k=1,\dots,K$ \textbf{in parallel}}
\State Draw $c=(e,\cross)$ with probability $p_c$, and $\mathbf{m}$
\State $\gamma\gets1$ with probability $\pjump$, else Eq.~\eqref{eq:gamma_adaptive}
\State Draw $\bu_a\neq\bu_b$ from $D$, and $\bm{\xi}$
\State $\mathbf{v}'\gets\mathbf{v}_k+\mathbf{m}\odot\left[\gamma(\bu_a-\bu_b)+\sigma\bm{\xi}\right]$
\If{$\mathbf{v}'\in[0,1]^d$ \textbf{and} $\Like(\mathbf{v}')>\Like^*$}
\State $\mathbf{v}_k\gets\mathbf{v}'$
\EndIf
\EndFor
\EndFor
\State Replace the dead points with $\mathbf{v}_1,\dots,\mathbf{v}_K$
\State Update $p_c$ from the accepted moves, Eqs.~\eqref{eq:reward}--\eqref{eq:bandit}
\end{algorithmic}
\end{algorithm}

Each iteration proceeds as in Algorithm~\ref{alg:nestde} and Fig.~\ref{fig:de}, where lines 3, 9 and 19 contain the elements specific to \nestde: the random split of the survivors into two halves and the adaptive choice of the step scale and crossover rate. The $N$ live points are sorted by likelihood, the $K$ lowest are removed, and the largest of their likelihoods sets the new threshold $\Like^*$. 
The $N-K$ survivors are then split at random into two halves of equal size: one provides the starting points (the clone half $C$), and the other supplies the DE differences (the donor half $D$).
Each new point is initialised from a randomly chosen point of $C$ and evolved for $\nsteps$ steps according to
\begin{equation}
\bu'=\bu+\mathbf{m}\odot\left[\gamma\,(\bu_a-\bu_b)+\sigma\bm{\xi}\right],
\label{eq:demove}
\end{equation}
where $\odot$ denotes the element-wise product and
\begin{itemize}
\item $\bu_a$ and $\bu_b$ are two distinct points randomly drawn from $D$;
\item $\mathbf{m}$ is a crossover mask that selects the coordinates that move: each entry is set to 1 (the coordinate moves) with probability $\cross$ and to 0 (it stays) otherwise, independently of the others, and one randomly chosen entry is always set to 1, so that every proposal moves at least one coordinate;\footnote{In many dimensions, changing all coordinates simultaneously is likely to produce a point outside the region $\Like>\Like^*$, leading to a rejection. Updating only a subset of coordinates makes the proposal effectively lower dimensional and increases the acceptance rate, at the cost of shorter steps.
}
\item $\gamma$ is the scale of the step, drawn at random for each proposal as described below; with probability $\pjump=0.1$ it is instead set to $\gamma=1$, so that the selected coordinates move by the full difference between two live points, which lets the point jump to another mode when $\bu_a$ and $\bu_b$ belong to different modes;
\item $\bm{\xi}$ is a vector of standard normal numbers, and $\sigma=10^{-4}$ is a small jitter, which ensures that every point of the region can be reached.
\end{itemize}
These moves preserve the uniform distribution over the constrained region for two reasons. First, the proposal is symmetric, $q(\bu'|\bu)=q(\bu|\bu')$, since the pair $(b,a)$ is as likely as $(a,b)$. This requires the donors not to change while a point moves, which is why the survivors are kept fixed during an iteration, and the moving points never act as donors. For a uniform target over the constrained region, the Metropolis acceptance probability then reduces to
\begin{equation}
\alpha(\bu\to\bu')=\min\left[1,\frac{I(\bu')\,q(\bu|\bu')}{I(\bu)\,q(\bu'|\bu)}\right]=I(\bu')\,,
\label{eq:acceptance}
\end{equation}
where $I(\bu)=1$ if $\bu$ lies inside the hypercube and $\Like(\bu)>\Like^*$, and 0 otherwise. 
Since the chain only visits points inside the region, $I(\bu)=1$ for the current point, and the ratio is always well defined: a proposal is accepted if it stays inside the region ($I(\bu')=1$) and rejected otherwise ($I(\bu')=0$). No additional random acceptance test is needed. The chain therefore satisfies detailed balance and leaves the uniform distribution unchanged.

Second, the chains start from the correct distribution. The survivors are independent draws from the uniform distribution above the new threshold, so any survivor selected at random is itself such a draw, and no burn-in is needed. Moreover, the starting points and the donors are drawn from two separate halves of the survivor population, chosen at random: no chain starts from one of its own donors, and the starting points are independent of the donors.

After $\nsteps$ steps, the $K$ new points join the survivors as live points. However, each new point starts as a copy of a survivor and becomes independent of its parent only after sufficient evolution. If $\nsteps$ is too small, correlations with the parent persist, so the resulting live points are no longer independent draws from the constrained prior. This can bias the volume estimate by more than the error bar derived in Sec.~\ref{sec:algorithm}. Thus, $\nsteps$ primarily controls the accuracy of \nestde, while the number of live points $N$ sets its statistical uncertainty. The number of steps also determines the computational cost: each iteration requires $K\nsteps$ likelihood evaluations, so a run with $K=N/2$ requires approximately $(D_{\rm KL}/\ln2)\,K\,\nsteps$ evaluations. A practical check that $\nsteps$ is sufficiently large is to verify that the results remain stable when it is increased.

\nestde\ offers two options for choosing $\gamma$ and $\cross$: fixed and adaptive moves. For fixed moves, we set $\cross=0.9$ and draw $\gamma=\gamma_0\,2^{s}$, with $s$ uniform in $[-3,1]$ and $\gamma_0=2.38/\sqrt{2\max(1,\cross d)}$,
corresponding to the scale derived in Sec.~\ref{sec:de_basics} for the average number of coordinates that move; line 9 of Algorithm~\ref{alg:nestde} then uses these values, and line 19 is skipped.
Since this scale is optimal only for Gaussian targets, the additional random factor $2^{s}$ explores a range of step sizes, helping to maintain efficiency also for curved regions or those bounded by the likelihood threshold. Adaptive moves, which are used by default, instead adjust $\gamma$ and $\cross$ during the run based on the performance of previous proposals, as described below.

\subsection{Adaptive moves}
\label{sec:adaptive}

\noindent By default, \nestde\ adapts the DE scale and crossover rate during the run, following the strategy used in DE-based MCMC samplers~\cite{Vrugt:2009}. Each proposal uses one of 24 combinations $c=(e,\cross)$ of an exponent $e\in\{-4,\dots,1\}$ and a crossover rate $\cross\in\{0.15,0.4,0.7,1\}$, with
\begin{equation}
\gamma=2^{e}\,\frac{2.38}{\sqrt{2|\mathbf{m}|}}\,,
\label{eq:gamma_adaptive}
\end{equation}
where $|\mathbf{m}|$ is the number of coordinates moved by the proposal. The combinations are drawn with probabilities $p_c$, initially set to equal values. After each iteration, each combination is assigned a reward based on the distance travelled by its accepted moves,
\begin{equation}
r_c=\frac{1}{n_c}\sum_{\rm accepted}\frac{\|\Delta\bu\|^2}{\ell^2}\,,
\label{eq:reward}
\end{equation}
where the sum runs over the accepted moves made with $c$, $\Delta\bu=\bu'-\bu$ is their displacement, and $n_c$ is the number of proposals made with $c$.
The normalisation $\ell^2$ is the median squared distance between a starting point and its nearest donor, computed over up to 256 starting points, making the reward independent of the size of the live point cloud.
Jumps with $\gamma=1$ are excluded. 
The reward therefore favours combinations that produce long moves with a high acceptance rate.

The rewards are smoothed with an exponential moving average and converted into new probabilities as
\begin{equation}
\bar r_c\gets0.7\,\bar r_c+0.3\,r_c\,,\qquad p_c=0.9\,\frac{\bar r_c^{\,2}}{\sum_{c'}\bar r_{c'}^{\,2}}+\frac{0.1}{24}\,,
\label{eq:bandit}
\end{equation}
where the second term keeps every combination in use. Combinations proposed fewer than 20 times in an iteration keep their previous $\bar r_c$. Since the probabilities are updated only between iterations, the proposal stays fixed while the new points are evolved, and the argument of Sec.~\ref{sec:iteration} still applies. 
Adaptation improves efficiency on most targets, although it brings no accuracy gain on long, curved ridges, where fixed moves are faster (Sec.~\ref{sec:beyond}).

\subsection{Optional moves}
\label{sec:optional}

\noindent Two optional moves, both switched off by default, extend \nestde\ to targets with additional structure.

\textit{Clustering.}
When the posterior contains separated modes, each new point is initialised in the same mode as its parent. Consequently, the relative populations of the modes are largely inherited from one iteration to the next, and only inter-mode moves can redistribute points according to the remaining prior volumes. In higher dimensions, however, the \(\gamma=1\) jumps are rarely accepted, so the relative mode populations can drift (Sec.~\ref{sec:default_sett}).

Clustering addresses this problem by identifying groups of nearby survivors and using them to guide the proposals. At each iteration, every survivor is linked to its four nearest neighbours if the likelihood at their midpoint exceeds the threshold. The resulting connected components define the clusters, with groups containing fewer than \(d+1\) points merged into a neighbouring cluster. DE moves then draw their donors either from the point's own cluster or from the full set of survivors, with the choice adapted as described in Sec.~\ref{sec:adaptive}. The \(\gamma=1\) jumps are replaced by moves from the point's cluster \(k\) to another randomly chosen cluster \(j\). These are performed either through a translation or using the affine map
\begin{equation}
\bu'=\bm{\mu}_j+A_j\,A_k^{-1}\,(\bu-\bm{\mu}_k)\,,
\label{eq:affine_jump}
\end{equation}
where \(\bm{\mu}\) and \(A\) denote the mean and the Cholesky factor of the covariance matrix of the survivors in each cluster. A jump is accepted only if \(\bu'\) lies above the threshold and belongs to cluster \(j\); for the affine map, the acceptance probability is additionally weighted by \(\min(1,\det A_j/\det A_k)\) to account for the volume change. Similarly, DE moves using donors from a cluster are rejected if they leave that cluster. These acceptance rules preserve the exactness of the moves for any clustering, although poorly identified clusters can reduce their acceptance rates.

Clustering is most useful when the posterior contains a few well-separated modes, each with at least a few tens of live points. For the eight-mode mixture at \(d=10\), it reduces the error in the mode weights by a factor of about seven, with about 8\% more likelihood evaluations, and, combined with four times the default number of steps, brings this error down to the level obtained with exact samples, without biasing the evidence. However, identifying the clusters at every iteration adds an overhead that does not depend on the cost of the likelihood. For inexpensive likelihoods such as our benchmarks, it increases the run time by a factor of 1.2 to 3 at $d\leq20$ with the default number of steps, less when more steps are taken, and by 3 to 10 at $d=100$; for expensive likelihoods, it matters less. By contrast, clustering offers little benefit when the modes overlap or greatly outnumber the live points: it leaves the results for the 64-mode mixture unchanged up to $d=50$, and on the egg-box it even biases the evidence from $d=10$ on.

\smallskip
\textit{Gibbs blocking.}
DE moves also lend themselves naturally to Gibbs-like blocking, since each proposal changes only a subset of coordinates. 
Block updates of this kind have recently been combined with nested sampling in the Slice-within-Gibbs kernel of Ref.~\cite{Yallup:2026swig}.
With fixed moves, the user can define parameter blocks that are updated one at a time in fixed cyclic order, using \(\gamma_0=2.38/\sqrt{2n_b}\) for a block of \(n_b\) parameters. Since the blocks are fixed and independent of the current point, the moves remain symmetric and exact.

Blocking can improve sampling efficiency when parameters form nearly independent groups. For a 100-dimensional block-diagonal Gaussian, blocks aligned with its structure recover the evidence with the default number of steps, whereas unblocked fixed moves produce a bias about 12 times the reported error. However, the choice of blocks is important: blocks that fail to capture the target correlations or parameters shared across blocks can bias the results. Blocking is therefore disabled by default.

\subsection{Implementation}
\label{sec:implementation}

\noindent The algorithm is designed around array operations that GPUs can execute efficiently. Live points are stored in an $N\times d$ array sorted by likelihood, so that the removed points and the two survivor subsets can be selected by their row indices. At each DE step, all $K$ moving points are updated through a single operation on a $K\times d$ array, followed by one vectorised likelihood evaluation. While the steps themselves must be executed sequentially, the $K$ likelihood evaluations within each step run in parallel. At a fixed ratio $K/N$, the number of sequential steps (the number of iterations times $\nsteps$) is independent of $N$, while on a GPU the time per step grows only slowly with $K$ until the hardware saturates (Sec.~\ref{sec:default_sett}).

The same structure also allows several independent runs to be executed together, with their dead points subsequently merged as described in Sec.~\ref{sec:batch}.

For runs with many live points, the dead points can be transferred to CPU memory during the run, preventing GPU memory usage from growing with the length of the run. For $N=5\times10^4$ live points at $d=100$, this reduces the memory needed from an estimated 24~GB to a measured 0.5~GB.

Our implementation, the Python package \nestdecode, is written in \texttt{JAX}~\cite{jax2018github}, its only dependency. The user provides the log-likelihood of a single point as a \texttt{JAX} function and, optionally, a prior transform. The code is publicly available, together with notebooks and scripts that reproduce the benchmarks of Sec.~\ref{sec:benchmarks}.


\section{Benchmarks and performance}
\label{sec:benchmarks}

\noindent To assess the performance of \nestde, we compare it with three widely used CPU-based nested samplers, \texttt{dynesty}~\cite{Speagle:2019ivv}, \texttt{UltraNest}~\cite{Buchner:2021cql} and \texttt{PolyChord}~\cite{Handley:2015fda,Handley:2015vkr}, as well as with nested slice sampling (\texttt{NSS})~\cite{Yallup:2026wnr}, a GPU-based nested sampler implemented in \texttt{blackjax}~\cite{Cabezas:2024ptd}, and with the GPU implementation of the acceptance walk of \texttt{bilby} (NS-AW)~\cite{Prathaban:2025qgg}, which, like \nestde, evolves the new points with DE moves.

All samplers are run on the same benchmark problems and hardware (Sec.~\ref{sec:default_sett}), with the same number of live points, each using its recommended settings and the same evidence stopping criterion. 
We restrict the comparison to nested samplers, which share the same output and stopping rule, and do not consider SMC samplers.
All of them are, like \nestde, gradient-free: they use only likelihood evaluations, so that their costs can be compared through the number of evaluations. We do not consider gradient-guided nested samplers~\cite{Lemos:2024}, which can be more efficient for smooth, high-dimensional likelihoods whose gradient is inexpensive, but require a differentiable likelihood and have a cost that is not measured by the number of likelihood evaluations alone.

To separate algorithmic gains from those due to hardware, we also run \nestde\ on the CPU; to separate them from those due to the software implementation, we compare the GPU samplers at equal numbers of likelihood evaluations, which, counting every proposed point, depend on the algorithm and its settings but not on the code or the hardware (Appendix~\ref{app:aw}).

The settings of all samplers and the detailed results are reported in Appendix~\ref{app:comparison} and Tables~\ref{tab:comparison_gpu} and~\ref{tab:comparison_cpu}.

\subsection{Benchmarks and metrics}
\label{sec:problems}

\noindent We consider a set of problems that reproduce the main difficulties of realistic targets, with evidence and posterior distributions known exactly or computable to high accuracy without a sampler. They are defined in Appendix~\ref{app:problems} and summarised in Table~\ref{tab:problems}:
\begin{itemize}
\item Gaussian distributions, either uncorrelated or strongly correlated; 
\item a Gaussian shell~\cite{Allanach:2008,Feroz:2007kg,Feroz:2008xx}, i.e., a thin spherical shell, which tests a curved region;
\item the egg-box likelihood~\cite{Feroz:2008xx}, with 18 separated maxima in two dimensions; for $d>2$, the parameters are grouped in $d/2$ pairs, each with its own egg-box, so that the number of maxima grows as $18^{d/2}$;
\item mixtures of 4, 8 or 64 Gaussians, to test whether the points are distributed appropriately across modes; 
\item the Rosenbrock function~\cite{Rosenbrock:1960} and its high-dimensional extension~\cite{Goodman:2010dyf,Pagani:2022}, the Rosenbrock chain, featuring a narrow curved ridge coupling neighbouring parameters.
\end{itemize}
For each run, we quantify the evidence accuracy as $\Delta\ln Z=\ln Z-\ln Z_{\rm true}$, expressed in units of the error bar $\sigma_{\ln Z}$ reported by the sampler. To quantify posterior accuracy, we use the Jensen--Shannon (JS) distance $\DJS$ between the estimated and exact distributions (Appendix~\ref{app:metrics}), which is 0 for identical distributions and 1 for distributions that do not overlap.
Finite sample size yields $\DJS>0$ even for a perfect sampler. Thus, we compare $\DJS$ with a reference value $\DJSref$, obtained by applying the same procedure to samples drawn directly from the exact posterior (Appendix~\ref{app:metrics}).

We regard a test as successful when $|\Delta\ln Z|\leq2.5\,\sigma_{\ln Z}$, with both quantities averaged over seeds, and when the median of $\DJS/\DJSref$ over seeds is at most 1.5.

We also record the number of likelihood evaluations and the wall-clock time, excluding the one-off \texttt{JAX} compilation, which takes up to half a minute at $d=100$.

\subsection{Performance with the default settings}
\label{sec:default_sett}

\noindent Unless stated otherwise, all tests use the default settings of \nestde,\footnote{The minimum of 50 steps provides a baseline amount of evolution even for low-dimensional problems. We check whether this is sufficient by verifying that the results remain stable when $\nsteps$ is increased.} 
\begin{equation}
{\setlength{\fboxsep}{6pt}\setlength{\fboxrule}{0.5pt}%
\fcolorbox{gray!60}{gray!6}{%
\begin{tabular}{@{}l@{\qquad}l@{}}
\multicolumn{2}{@{}l}{\small\textsc{Default settings}}\\[1pt]
\hline\noalign{\vskip 2pt}
live points & $N=\max(500,\,20d)$\\
batch size & $K=N/2$\\
steps per new point & $\nsteps=\max(3d,\,50)$\\
stopping tolerance & $\Delta_{\ln Z}=0.1$\\
moves & adaptive (Sec.~\ref{sec:adaptive})
\end{tabular}}}
\label{eq:defaults}
\end{equation}
These defaults balance speed and accuracy across our benchmark suite: in a systematic scan of $N$, $\nsteps$ and $K/N$, no other choice recovered more targets at a comparable run time. When a target is not recovered with these defaults, the setting to increase is the number of steps per new point, which reduces the bias left by correlated new points, whereas a larger $N$ only reduces the statistical errors (Sec.~\ref{sec:beyond}). All benchmark runs use an NVIDIA RTX PRO 500 Blackwell laptop GPU, with 1792 CUDA cores and 6~GB of GDDR7 memory, and an Intel Core Ultra 7 255H CPU, with 16 cores (6 performance, 8 efficiency and 2 low-power cores) and 64~GB of memory, and \texttt{JAX} 0.11.2 in double precision.

\begin{table}[htb]
\caption{Largest dimension at which \nestde, with the default settings, recovers the evidence ($|\Delta\ln Z|\leq2.5\,\sigma_{\ln Z}$) and the posterior ($\DJS/\DJSref\leq1.5$), over ten seeds, or 40 near these thresholds. More steps per new point also recover the evidence of the egg-box and the Rosenbrock chain at $d=100$, but not the mode weights of the mixtures beyond $d=5$ (Sec.~\ref{sec:beyond}).}
\label{tab:summary}
\begin{ruledtabular}
\begin{tabular}{lccc}
Problem & Tested $d$ & Evidence & Posterior \\
\hline
Gaussian & 2--100 & 100 & 100 \\
Correlated Gaussian & 2--100 & 100 & 100 \\
Gaussian shell & 2, 10 & 10 & 10 \\
Gaussian mixtures & 2--100 & 50 & 5 \\
Egg-box & 2--100 & 20 & 2 \\
Rosenbrock chain & 2--100 & 10 & 5 \\
\end{tabular}
\end{ruledtabular}
\end{table}

\begin{figure*}[t]
\centering
\figfile{\textwidth}{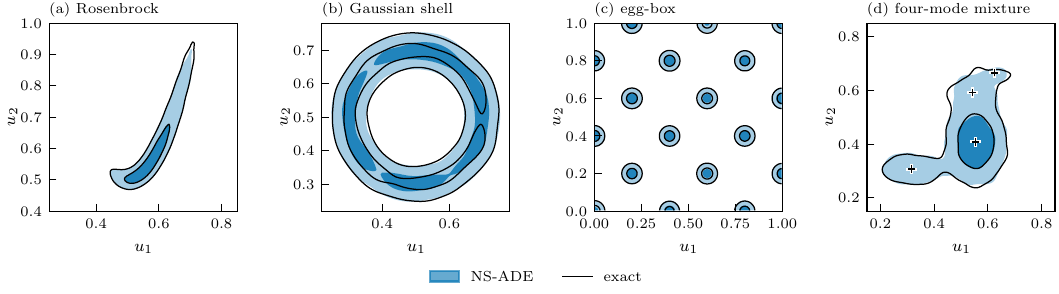}
\caption{Two-dimensional posteriors in hypercube coordinates: (a) Rosenbrock function, (b) Gaussian shell, (c) egg-box, (d) four-mode mixture. The filled contours show \nestde\ with the default settings, obtained by merging the dead points of three independent runs into a single run (Sec.~\ref{sec:batch}), and the black lines show exact samples processed in the same way. The contours enclose 39.3\% and 86.5\% of the probability, which in two dimensions correspond to the $1\sigma$ and $2\sigma$ levels of a Gaussian. Plus signs in (d) mark the centres of the modes.}
\label{fig:lowd}
\end{figure*}

\smallskip
\textit{Accuracy.} Table~\ref{tab:summary} reports, for each problem, the largest dimension at which \nestde\ recovers the evidence and the posterior with the default settings.
For the Gaussian targets, including the strongly correlated one, both are recovered up to $d=100$, the largest dimension tested, and for the Gaussian shell at both $d=2$ and $d=10$. For the multimodal targets, the evidence is recovered up to $d=50$ for the mixtures and $d=20$ for the egg-box, and the posterior up to $d=5$ for the mixtures and $d=2$ for the egg-box. The Rosenbrock chain is the hardest case, with the evidence recovered up to $d=10$ and the posterior up to $d=5$. With more steps per new point, the evidence of the egg-box and of the Rosenbrock chain is also recovered at $d=100$ (Sec.~\ref{sec:beyond}). All two-dimensional tests pass both criteria (Fig.~\ref{fig:lowd}), the egg-box only narrowly; the detailed results of the low-dimensional problems are listed in Table~\ref{tab:lowd} of Appendix~\ref{app:problems}.

\begin{figure}[t]
\centering
\figfile{\columnwidth}{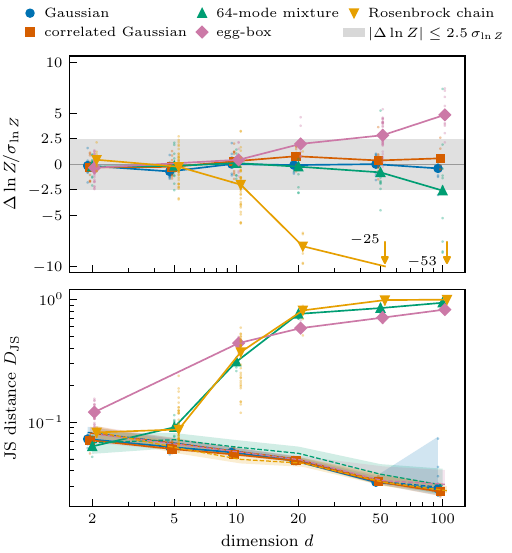}
\caption{Accuracy as a function of the dimension with the default settings. Top: evidence bias in units of the reported error; the grey band marks $|\Delta\ln Z|\leq2.5\,\sigma_{\ln Z}$, and points beyond the axis are shown at its edge with their values. Bottom: JS distance $\DJS$ of the posterior (markers; Sec.~\ref{sec:problems}) and its exact-sample reference $\DJSref$ (bands of the same colour: 5--95\% range; dashed lines: median). Markers show the mean (top) or the median (bottom) over ten seeds, or 40 for the few cases close to our thresholds.}
\label{fig:scaling}
\end{figure}

\smallskip
\textit{Evidence and posterior.} Figure~\ref{fig:scaling} shows how the two metrics change with dimension. The posterior always fails first: as the dimension increases, $\DJS$ exceeds its reference value while the evidence remains accurate, as also happens for the eight-mode mixture at $d=10$ and the six-dimensional Rosenbrock chain. The evidence is more robust. NS estimates the shrinkage of the prior volume from the number of live points and the ordering of their likelihoods alone, regardless of how the points are distributed among the modes. When the modes have the same peak height and are related by a linear change of coordinates, as in the eight-mode mixture, the volume above any threshold shrinks at the same rate in each of them, so that an incorrect allocation of points biases the posterior weights but does not by itself bias the evidence; for the 64-mode mixture, whose modes differ in height, the evidence also remains within its error bar up to $d=50$. Similarly, a small region of the posterior can be lost without a visible effect on $\ln Z$: the secondary mode of $x_1$ in the 100-dimensional Rosenbrock chain, which holds about 2\% of the probability, is often lost while the evidence is recovered (Sec.~\ref{sec:beyond}).

The multimodal targets show this effect more clearly. Up to $d=5$, \nestde\ achieves the same accuracy as an ideal nested sampler with identical settings. At $d=10$, however, the relative populations of the modes no longer reflect their prior volumes, and the estimated mode weights begin to deviate from their exact values (Appendix~\ref{app:metrics}). This discrepancy arises from the moves, which rarely carry points from one mode to another, and can be mitigated by increasing the number of steps (Sec.~\ref{sec:beyond}). When the modes are few and well separated, the optional clustering of Sec.~\ref{sec:optional} is more efficient: its jumps between clusters let points move between modes, so that their populations relax towards the correct shares.

\begin{figure}[t]
\centering
\figfile{\columnwidth}{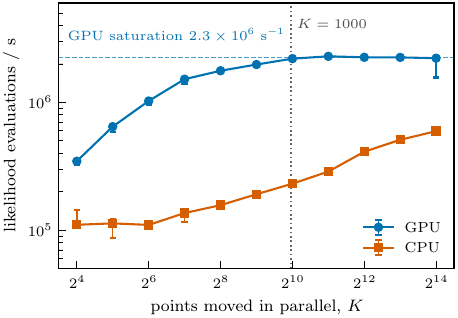}
\caption{Likelihood evaluations per second for one DE step of $K$ points on the 100-dimensional correlated Gaussian, in double precision, on the GPU and CPU of Sec.~\ref{sec:default_sett}. The dotted line marks $K=1000$, the value used in the default runs at $d=100$ ($N=2000$, $K=N/2$).}
\label{fig:throughput}
\end{figure}

\smallskip
\textit{Run time.} The run time of a nested sampler is set by the number of likelihood evaluations it needs and by the rate at which it performs them. The first depends on $\nsteps$ and $N$ (Sec.~\ref{sec:iteration}) and is compared with that of other samplers below. For the second, Fig.~\ref{fig:throughput} shows that the GPU throughput grows with the number $K$ of points moved in parallel up to $K\simeq10^{3}$, where it saturates at about $2.3\times10^{6}$ likelihood evaluations per second for this likelihood, roughly ten times that of the 16-core CPU.
A full run also includes operations that gain less from the GPU, such as sorting the live points and updating the adaptation, so the overall gain is smaller: on our benchmarks, a run on the GPU is three to seven times faster than on the CPU (Appendix~\ref{app:comparison}).

Below saturation, the time of a step grows much more slowly than $K$, and, for a fixed ratio $K/N$, the number of sequential steps does not depend on $N$ (Sec.~\ref{sec:implementation}). Adding live points therefore costs much less time than the increase in likelihood evaluations would suggest: for the Gaussian mixtures and the two-dimensional egg-box, going from $N=500$ to 8000 multiplies the number of evaluations by 16, but the run time only by three to five. Since more live points reduce the statistical uncertainty of both the evidence and the posterior, including the mode weights (Sec.~\ref{sec:beyond}), increasing $N$ is an inexpensive way to improve the precision of a run.

\smallskip
\textit{Single precision.} Except for Fig.~\ref{fig:rosenbrock}, all the results of this paper use double precision. In single precision, the default of \texttt{JAX}, \nestde\ gives the same evidence and posterior on all our benchmark problems, within the scatter between seeds, and runs at $d=100$ are 8 to 13 times faster.\footnote{On recent NVIDIA GPUs, \texttt{JAX} computes single-precision matrix products in a faster, less accurate format (TF32, with about three significant digits) by default. \nestdecode\ computes its own matrix products in full precision, except in the optional clustering; for likelihoods that contain matrix products, and when clustering is used, the user can obtain full precision by setting \texttt{jax\_default\_matmul\_precision} to \texttt{highest}, as we did for all single-precision runs in this paper.}

\smallskip
\textit{Comparison with other samplers.} The results of the other samplers at their recommended settings are reported in Appendix~\ref{app:comparison}. Since these settings imply very different amounts of work per new point, we also compare the three GPU samplers at matched budgets, i.e., with the same number of likelihood evaluations per new point, in Appendix~\ref{app:aw}. Three main results emerge:
\begin{enumerate}[label=(\roman*)]
    \item At equal cost, \nestde\ is more accurate on high-dimensional correlated targets. At the budget of \nestde, NS-AW and \texttt{NSS} overestimate the evidence of the correlated Gaussian at $d\geq50$, while their posteriors look correct, and they need two to eight times more likelihood evaluations to recover it. This advantage comes from the adaptive step size and crossover of \nestde, as we show in Appendix~\ref{app:aw} by comparing its algorithm with that of NS-AW.
    \item On low-dimensional multimodal and curved targets, \nestde\ and NS-AW perform comparably: NS-AW needs fewer evaluations on some of them, while \nestde\ with clustering needs fewer on mixtures of a few separated modes; on the 64-mode mixture at $d=10$, only NS-AW recovers the mode weights within our budgets, at several tens of times the default cost of \nestde. \texttt{NSS} recovers neither the egg-box, nor the eight-mode mixture, nor the ten-dimensional chain.
    \item \nestde\ combines a high evaluation rate with few evaluations. On the GPU, it evaluates the likelihood two to five million times per second on our benchmarks, more than \texttt{NSS} on every problem and more than NS-AW on all but the 100-dimensional correlated Gaussian, although these rates also reflect the implementations (Table~\ref{tab:comparison_gpu}); as shown above, it also needs as few or fewer evaluations for a given accuracy on most problems. On the CPU, it is faster than \texttt{dynesty}, \texttt{UltraNest}, \texttt{PolyChord} and \texttt{bilby} on every problem, also in total CPU time.
\end{enumerate}
Since our benchmark likelihoods are analytic and inexpensive, the run times reported above mostly reflect the computational overhead of the samplers themselves.

\subsection{Beyond the default settings}
\label{sec:beyond}
\begin{figure*}[t]
\centering
\figfile{\textwidth}{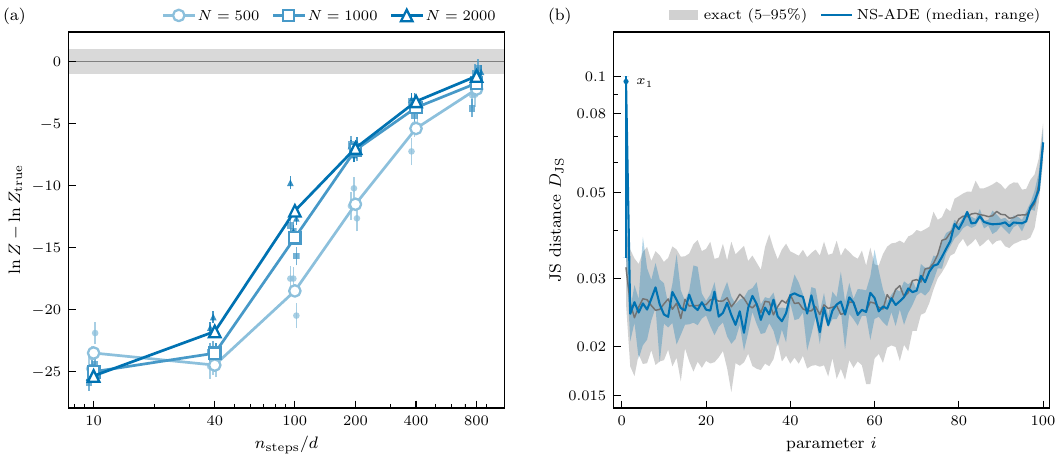}
\caption{Results for the 100-dimensional Rosenbrock chain with fixed moves ($K=N/2$), in single precision. (a) Evidence bias as a function of the number of steps per new point, for different $N$: individual seeds with their reported errors (small points) and means over three or four seeds (open symbols); grey band: $\pm1$ in $\Delta\ln Z$. (b) JS distance for the one-dimensional marginal of each parameter, for $N=2000$ and $\nsteps=800d$: median and range over four seeds (blue), and 5--95\% range and median of the exact-sample reference (grey band and line; see Appendix~\ref{app:metrics}).}
\label{fig:rosenbrock}
\end{figure*}
\noindent The default settings do not recover every target equally well. The remaining discrepancies are of two kinds, which call for different adjustments to the settings:
\begin{itemize}
\item \textit{Statistical errors}, which decrease as the number of live points grows, such as the uncertainty of the evidence and the noise in the posterior. Since the run time on a GPU grows much more slowly than $N$ (Sec.~\ref{sec:default_sett}), increasing $N$ is an inexpensive way to reduce them.
\item \textit{Systematic biases}, which arise when too few steps are taken for the new points to become independent of their parents (Sec.~\ref{sec:iteration}) and are reduced by taking more steps per new point. They affect the evidence of targets with strong, curved correlations among many parameters, and the mode weights of multimodal targets in many dimensions.
\end{itemize}
In real applications, the true evidence and posterior are unknown, but both kinds of error can still be detected. Statistical errors are estimated from the run itself, through the error bar of $\ln Z$ and the effective number of posterior samples. Systematic biases are not captured by these estimates; instead, they show up when runs are compared: independent runs give values of $\ln Z$ that scatter more than their error bars, or posteriors that disagree, for instance, in the mode weights. The results may also change when $\nsteps$ is increased.

All the failures of our benchmarks with the default settings are systematic: in our scan of $N$, $\nsteps$ and $K/N$, only increasing $\nsteps$ allowed \nestde\ to recover additional targets. With four times the default number of steps, at about four times the run time, \nestde\ also recovers the posterior of the six-dimensional Rosenbrock chain and the evidence of the egg-box up to $d=100$, though not its posterior, and $\DJS/\DJSref$ for the multimodal targets at $d=10$ decreases by a quarter to a half.
With sixteen times the default number of steps, it also recovers the posterior of the ten-dimensional chain. The mode weights of the mixtures are an exception: from $d=20$ on, they do not improve with up to sixteen times the default number of steps.

The hardest target, the 100-dimensional Rosenbrock chain, is recovered only with about $800d$ steps per new point, more than 250 times the default.
This chain, Eq.~\eqref{eq:chain} of Appendix~\ref{app:problems}, is a hard test for samplers~\cite{Goodman:2010dyf,Pagani:2022}: its posterior is concentrated on a narrow curved ridge, $x_{i+1}\simeq x_i^2$, which couples all the parameters. 
As the likelihood threshold rises, the parameters switch one after the other from values close to zero to values close to one. Shifting this transition by one parameter along the chain requires changing several neighbouring parameters together, each by a different amount. Straight-line moves can achieve this only through small steps. With too few steps, the live points lag behind the transition, leading to an underestimate of the evidence. With the default settings, $\Delta\ln Z\simeq-25$ at $d=100$.

Figure~\ref{fig:rosenbrock}(a) shows how this bias changes with the number of steps, for the fixed moves of Sec.~\ref{sec:iteration} and $N=500$, 1000 and 2000. 
Up to $\nsteps=40d$, the bias stays close to its value with the default settings; from there on, it decreases steadily as $\nsteps$ grows and, at the largest $\nsteps$, also as $N$ grows. With $\nsteps=800d$, \nestde\ recovers the evidence within our success criterion for all three values of $N$, but only narrowly: as $N$ grows, the bias decreases, from $\Delta\ln Z\simeq-2.2$ to $-1.2$, but so does the reported error, and the bias remains about two reported errors in each case.
The adaptive moves reach a similar bias with the same number of likelihood evaluations, but take about 70\% longer.

The posterior is also recovered, with one exception. Figure~\ref{fig:rosenbrock}(b) shows that the JS distance of every one-dimensional marginal is compatible with its reference except for $x_1$, where a small secondary mode near $x_1=-1$, containing about 2\% of the probability, is lost or under-populated in most runs and over-weighted in one.

These runs are long: in double precision, they nearly saturate the GPU, and run time grows almost proportionally to $N$, from about 1.5 hours for $N=1000$ to 3 hours for $N=2000$. Figure~\ref{fig:rosenbrock} therefore uses single precision, in which the same runs take about 12 and 20 minutes.

\section{GW150914: A gravitational-wave benchmark}
\label{sec:gw}

\noindent As a physical example, we analyse the binary black-hole merger GW150914~\cite{LIGOScientific:2016aoc,LIGOScientific:2016vlm} with \nestde\ and NS-AW. We use the waveform, likelihood and priors released with Ref.~\cite{Prathaban:2025qgg} for its 4s analysis, but apply them to the public LIGO data~\cite{LIGOScientific:2019lzm} rather than to a simulated signal. This example isolates again the performance difference between the two samplers that occurs due to the \nestde\ implementation and algorithm. We do not apply the optimisations common in gravitational-wave inference, such as relative binning~\cite{Cornish:2010kf,Zackay:2018qdy,Leslie:2021ssu,Narola:2023men}, reduced order quadratures~\cite{Canizares:2014fya,Smith:2016qas,Morisaki:2023kuq}, analytic marginalisation~\cite{Thrane:2018qnx} or adapted coordinates~\cite{Roulet:2022kot}.
A dedicated implementation of \nestde\ for gravitational-wave inference, which exploits the structure of the likelihood, is presented in Ref.~\cite{LVKcompanion}.

\begin{table}[b]
\caption{GW150914 with \nestde\ and NS-AW, one run each. Wall time on an NVIDIA RTX 4500 Ada GPU, including compilation for \nestde\ and excluding about 20~s of compilation for NS-AW; $n_{\mathcal L}$: likelihood evaluations performed after the initial live points, including, for \nestde, those of proposals outside the prior, which NS-AW instead redraws without evaluating them; $\ln Z$: logarithm of the evidence, relative to the noise-only model, and its reported error; parameters: medians and 90\% intervals, with the effective spin $\chi_{\rm eff}\equiv (m_1s_{1z}+m_2s_{2z})/(m_1+m_2)$ and masses in the detector frame.
 }
\label{tab:gw}
\begin{ruledtabular}
\begin{tabular}{lcc}
 & \nestde & NS-AW \\
\hline
Wall time [min] & 14.8 & 41.9 \\
$n_{\mathcal L}$ & $3.1\times10^{7}$ & $4.5\times10^{7}$ \\
$\ln Z$ & $244.19\pm0.17$ & $244.56\pm0.17$ \\
\hline
$\mathcal{M}_c\,[M_\odot]$ & $30.6^{+1.8}_{-1.6}$ & $30.8^{+1.6}_{-1.5}$ \\
$q$ & $0.84^{+0.15}_{-0.19}$ & $0.88^{+0.11}_{-0.20}$ \\
$\chi_{\rm eff}$ & $-0.06^{+0.12}_{-0.12}$ & $-0.05^{+0.11}_{-0.12}$ \\
$d_L\,[{\rm Mpc}]$ & $431^{+162}_{-161}$ & $459^{+145}_{-156}$ \\
$\iota\,[{\rm rad}]$ & $2.54^{+0.43}_{-0.65}$ & $2.56^{+0.42}_{-0.52}$ \\
\end{tabular}
\end{ruledtabular}
\end{table}

\begin{figure*}[t]
\centering
\figfile{\textwidth}{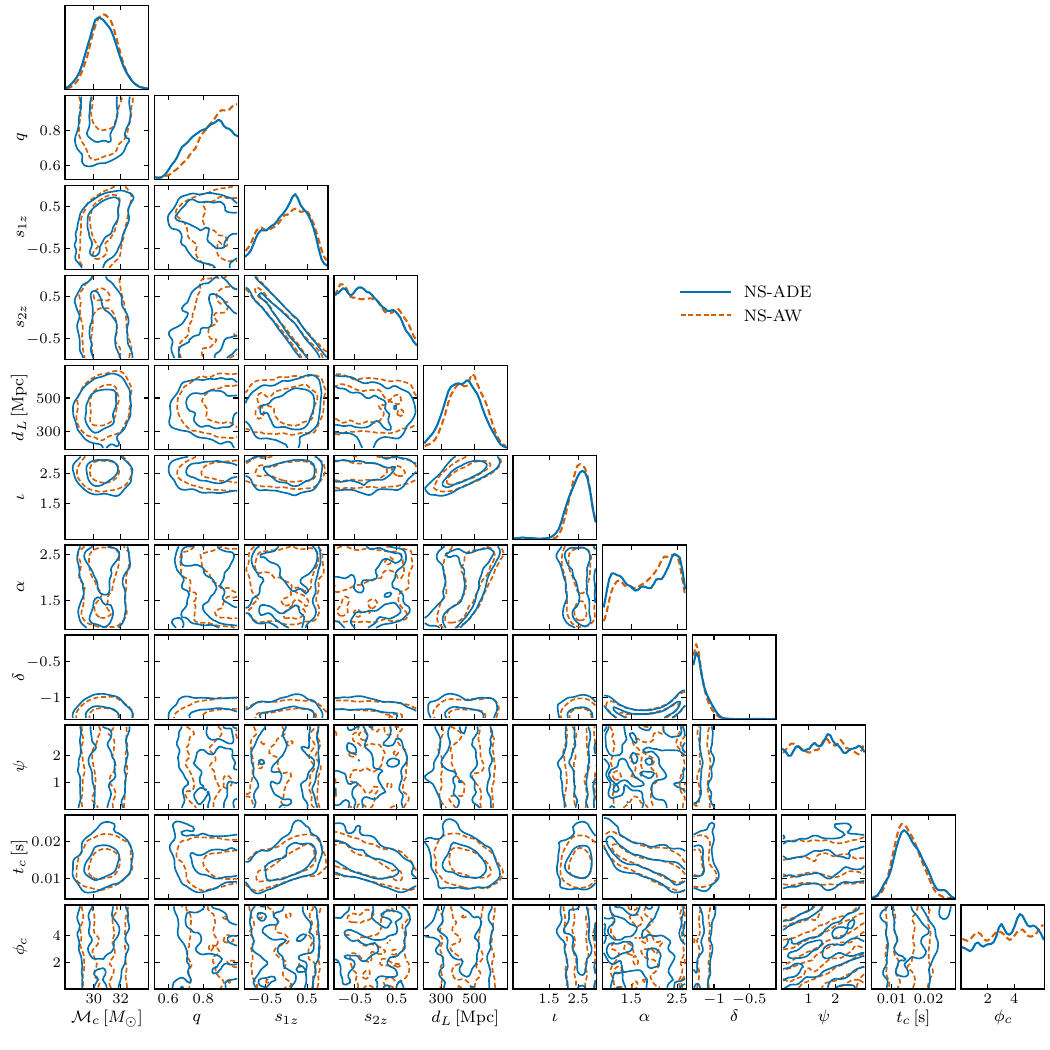}
\caption{Posterior of GW150914 from \nestde\ (blue, solid) and NS-AW (orange, dashed): one-dimensional marginals and contours enclosing 50\% and 90\% of the probability for the 11 sampled parameters, from 8000 equally weighted samples of each run. Masses are in the detector frame, and $\alpha$, $\delta$, $\psi$ and $\phi_c$ are in radians.}
\label{fig:gw}
\end{figure*}

We use 4s of Hanford and Livingston strain data centred on the event, sampled at 4096Hz and tapered with a Tukey window with a 0.4s roll-off. The noise power spectral densities are estimated with Welch's method from 4096s of data around the event. The likelihood is the standard Gaussian-noise likelihood, evaluated on the full frequency grid between 20 and 1024Hz and normalised to the noise-only model, so that the evidence $Z$ is the Bayes factor between the signal and noise models. We model the signal with the aligned-spin waveform IMRPhenomD~\cite{Husa:2015iqa,Khan:2015jqa}, as implemented in \texttt{ripple}~\cite{Edwards:2023sak}, and compute the detector response and likelihood with \texttt{jim}~\cite{Wong:2023lgb}.
We sample all 11 parameters of this model: the detector-frame chirp mass $\mathcal{M}_c$, the mass ratio $q=m_2/m_1$, the components $s_{1z}$ and $s_{2z}$ of the two spins along the orbital angular momentum, the luminosity distance $d_L$, the inclination $\iota$, the sky position $(\alpha,\delta)$, the polarisation angle $\psi$, and the coalescence time $t_c$ and phase $\phi_c$; calibration uncertainties are not included.
The priors are those of Ref.~\cite{Prathaban:2025qgg}: uniform in $\mathcal{M}_c\in[25,50]\,M_\odot$, in $q\in[0.25,1]$ and in $s_{1z}$ and $s_{2z}$, proportional to $d_L^2$, isotropic in the sky position and orientation, and uniform in the remaining parameters.

Both samplers follow the setup of Ref.~\cite{Prathaban:2025qgg}, with $N=1400$ live points, half of which are replaced at each iteration, and the stopping rule of Sec.~\ref{sec:algorithm}; they run in double precision on an NVIDIA RTX 4500 Ada GPU. On this problem, the default number of steps of \nestde, $\nsteps=50$ at $d=11$, is too small: with 30 steps per new point, the values of $\ln Z$ from different seeds differ by about 2.5, some fifteen times their reported error, and with 88 steps still by about 0.5. As discussed in Sec.~\ref{sec:beyond}, such scatter signals a systematic bias, which more steps per new point reduce. Therefore, we set $\nsteps=80d$, comparable to the length of the NS-AW walks, with the fixed moves of Sec.~\ref{sec:iteration}.
The number of steps needed depends on the parametrisation: in coordinates adapted to the signal~\cite{Roulet:2022kot}, which remove the strongest correlations, such as that between the chirp mass and the coalescence time, DE moves are efficient~\cite{LVKcompanion}.

NS-AW uses the kernel released with Ref.~\cite{Prathaban:2025qgg}, which aims at $\nacc=60$ accepted steps per new point, with at most 5000 proposals per walk. Proposals that fall outside the prior are redrawn without evaluating the likelihood, but they count towards this limit. Walks near the edge of the prior redraw more often and reach the limit after fewer steps, so that, for most of the run, the walks of a batch stop at different lengths before reaching the target: on average, NS-AW makes about 24 accepted steps and 1300 likelihood evaluations per new point. Unlike \nestde, NS-AW treats the right ascension, polarisation angle and coalescence phase as periodic.

Table~\ref{tab:gw} and Fig.~\ref{fig:gw} summarise one run of each sampler. The posteriors agree: the medians of all parameters differ by less than half a posterior standard deviation, with the largest difference in the mass ratio. The two values of $\ln Z$ differ by 0.37, or 1.5 times their combined reported error. \nestde\ uses about two thirds of the likelihood evaluations of NS-AW, although its count also includes the proposals outside the prior, and about a third of its time. Two effects slow down NS-AW. First, it wastes GPU work. On the GPU, all the walks of a batch are evolved together, as a single array operation, so a walk that has stopped cannot leave the batch: its point is still computed at every step, and the result is discarded, until the longest walk ends. Since the walks of NS-AW stop at different lengths, the GPU computes the likelihood about $6.8\times10^{7}$ times for NS-AW in total. In \nestde, all walks take the same number of steps and end together, so no work is wasted. Second, each step of NS-AW is about 1.3 times more expensive.

\section{Conclusions}
\label{sec:conclusions}

\noindent We have presented \nestde, a general-purpose gradient-free nested sampler that generates batches of new points using parallel DE moves. The live-point population automatically sets the scale and orientation of the proposals, while the prior-volume evolution is correctly accounted for at any batch size. Each step consists of array operations followed by a single batched likelihood evaluation, making \nestde\ well suited to GPUs.

On benchmark problems with known solutions, the default settings recover both the evidence and posterior of Gaussian targets, including strongly correlated ones, up to $d=100$, and the evidence of multimodal targets up to $d=50$ for the mixtures and $d=20$ for the egg-box. With more steps per new point, \nestde\ also recovers the evidence of the egg-box up to $d=100$, as well as the evidence and, apart from a small secondary mode, the posterior of the 100-dimensional Rosenbrock chain, where many parameters must move together along a curved ridge. At $d=100$, single-precision runs give the same results as double-precision runs while being 8 to 13 times faster.

With the same number of live points and on the same hardware, \nestde\ is faster than \texttt{dynesty}, \texttt{UltraNest}, \texttt{PolyChord} and \texttt{bilby} on every problem considered. At matched numbers of likelihood evaluations, the adaptive step size and crossover of its DE moves allow it to recover the evidence of high-dimensional correlated targets on which the GPU acceptance walk and nested slice sampling are biased, while it performs comparably to the acceptance walk on low-dimensional multimodal and curved targets.
When run with the moves of the acceptance walk, \nestde\ shows the same bias, confirming that its core advantage comes from its adaptive moves.

Our tests also suggest a few practical recommendations. First, the evidence error bar accounts only for the statistical uncertainty of the volume estimate: with too few steps, the evidence can be biased well beyond this error bar. It is therefore good practice to check that the results are stable when $\nsteps$ and $N$ are increased, and to compare independent runs. Second, the number of steps required depends on the problem: the default settings suffice for Gaussian targets up to $d=100$, whereas the 100-dimensional Rosenbrock chain requires about $800d$ fixed steps. Third, for multimodal targets, the relative mode weights can be inaccurate even when the evidence is correct. At $d=10$, this error stems from insufficient moves between modes and can be reduced by taking more steps per new point and, more slowly, by increasing the number of live points, or, for a few well-separated modes, by switching on clustering; for the 64-mode mixture from $d=20$ on, however, more steps do not reduce it. Finally, small posterior features can be missed even when the evidence is correct. One example is the small secondary mode of $x_1$ in the 100-dimensional Rosenbrock chain, which contains about 2\% of the probability but is lost or under-populated in most runs. Since such features change $\ln Z$ by only a few hundredths, they can only be identified by examining the posterior directly.

\nestdecode\ works with any likelihood written in \texttt{JAX}, without changes to the sampler, on either a CPU or a GPU. Section~\ref{sec:gw} applies it to GW150914, where, with a standard likelihood and no problem-specific optimisation, it gives a posterior consistent with that of the GPU acceptance walk in about a third of the time.
For a fixed model, the run time can be reduced further by implementing the full iteration directly in CUDA. This allows the data to remain in fast GPU memory, exploits the structure of the likelihood and avoids the overhead of launching many small operations. In Ref.~\cite{LVKcompanion}, this approach is applied to gravitational-wave inference with LIGO--Virgo--KAGRA data, bringing the analysis of an event down to a fraction of a second on a consumer GPU.

For reproducibility, \nestdecode\ is publicly available at 
\url{https://github.com/Mauropieroni/NestDE}, together with notebooks and scripts to generate the benchmarks of Sec.~\ref{sec:benchmarks}. Natural extensions include running on multiple GPUs, exploiting the block structure of specific forward models with Gibbs blocking, and applying the sampler to further inference problems in cosmology and gravitational-wave astronomy.
To avoid unnecessary redevelopment of software, we are planning to make the adaptive DE kernel of \nestde\ available in other packages, starting with a contribution to \texttt{blackjax}~\cite{Cabezas:2024ptd}.

\begingroup\renewcommand{\addcontentsline}[3]{}
\begin{acknowledgments}
\noindent The idea behind this work first took shape during the workshop ``Listening to the Cosmos: New Frontiers in Gravitational Wave Physics'' at the Galileo Galilei Institute for Theoretical Physics (Florence, August--September 2026). We thank the GGI for its hospitality.
We thank Jes\'us Torrado for interesting discussions during the early stages of this project, and David Yallup for extensive comments on the draft.

The work of CC and MP is supported by the Comunidad de Madrid under the Programa de Atracción de Talento Investigador with number 2024-T1TEC-31343 and by the Spanish Ministerio de Ciencia, Innovación y Universidades (MICIU) / Agencia Estatal de Investigación (AEI) under project PID2025-173920NA-C22.
CC acknowledges support from Fondazione Angelo Della Riccia.
JA is supported by a fellowship from the Kavli Foundation. 
\end{acknowledgments}

\section*{AI use disclosure}
\noindent Claude and Claude Code (Anthropic) were used in the development of the code and the analysis scripts, and in the preparation of this manuscript. All generated outputs were reviewed and verified by the authors, who take full responsibility for the content of this paper.
\endgroup

\appendix

\section{Benchmark problems}
\label{app:problems}
\noindent Our benchmark problems reproduce, in a controlled setting, the features that make realistic posteriors hard to sample: many parameters, strong correlations, curved degeneracies, separated modes and nonlinear couplings between parameters. For all of them, the evidence and posterior are known exactly or can be computed to high accuracy without a sampler. Table~\ref{tab:problems} lists their dimensionalities, the posterior features they test, and the methods used to obtain the exact references. All likelihoods are defined in hypercube coordinates $\bu\in[0,1]^d$, with a uniform prior, and $\mathbf{x}$ denotes the physical coordinates when a rescaling is used. The detailed results of the low-dimensional problems with the default settings are listed in Table~\ref{tab:lowd}.

\begin{table}[t]
\caption{Benchmark problems, with the feature of realistic posteriors that each of them tests and the method used to compute the exact evidence and posterior.}
\label{tab:problems}
\begin{ruledtabular}
\begin{tabular}{llll}
Problem & $d$ & Feature & Exact reference \\
\hline
Gaussian & 2--100 & dimension & closed form \\
Correlated Gaussian & 2--100 & correlations & closed form \\
Gaussian shell & 2, 10 & curved region & quadrature \\
Gaussian mixtures & 2--100 & mode weights & closed form \\
Egg-box & 2--100 & many modes & grid \\
Rosenbrock chain & 2--100 & curved ridge & transfer matrix \\
\end{tabular}
\end{ruledtabular}
\end{table}

\begin{table*}[t]
\caption{Low-dimensional problems with the default settings (ten seeds; 40 for the cases close to our thresholds). $\Delta\ln Z$: mean bias; scatter: standard deviation over seeds; $\sigma_{\ln Z}$: mean reported error; $\DJS/\DJSref$: median over seeds of the posterior distance relative to its exact-sample reference; $n_{\mathcal L}$: likelihood evaluations; $t$: mean GPU wall time per run, excluding compilation and start-up.}
\label{tab:lowd}
\begin{ruledtabular}
\begin{tabular}{lcccccccc}
Problem & $d$ & $\ln Z_{\rm true}$ & $\Delta\ln Z$ & scatter & $\sigma_{\ln Z}$ & $\DJS/\DJSref$ & $n_{\mathcal L}$ & $t$ [s] \\
\hline
Correlated Gaussian & 10 & $-36.352$ & $+0.07$ & 0.36 & 0.30 & 0.95 & $6.7\times10^{5}$ & 0.18 \\
Gaussian & 20 & $0.000$ & $-0.02$ & 0.18 & 0.30 & 0.97 & $8.4\times10^{5}$ & 0.18 \\
Rosenbrock & 2 & $-5.804$ & $+0.01$ & 0.14 & 0.12 & 1.07 & $1.5\times10^{5}$ & 0.06 \\
Gaussian shell & 2 & $0.228$ & $+0.00$ & 0.09 & 0.08 & 1.00 & $1.0\times10^{5}$ & 0.04 \\
Gaussian shell & 10 & $-7.442$ & $-0.02$ & 0.14 & 0.17 & 1.02 & $2.4\times10^{5}$ & 0.08 \\
Egg-box & 2 & $235.856$ & $-0.05$ & 0.14 & 0.13 & 1.47 & $1.8\times10^{5}$ & 0.04 \\
Mixture (4 modes) & 2 & $0.000$ & $-0.02$ & 0.10 & 0.08 & 1.19 & $1.1\times10^{5}$ & 0.03 \\
Mixture (8 modes) & 10 & $0.000$ & $+0.06$ & 0.22 & 0.26 & 14.86 & $5.2\times10^{5}$ & 0.17 \\
Rosenbrock chain & 6 & $-23.052$ & $+0.02$ & 0.30 & 0.23 & 2.00 & $4.5\times10^{5}$ & 0.12 \\
\end{tabular}
\end{ruledtabular}
\end{table*}

\paragraph{Gaussian distributions.} The uncorrelated Gaussian tests the scaling with dimensionality,
\begin{equation}
\ln\Like=-\frac{1}{2}\sum_{i=1}^{d}\frac{(u_i-0.5)^2}{s^2}-d\ln\!\left(s\sqrt{2\pi}\right),
\end{equation}
with $s=0.05$, so that $\ln Z=0$, up to the negligible mass outside the hypercube. The correlated Gaussian tests sampling a long, thin region not aligned with the parameter axes,
\begin{equation}
\ln\Like=-\frac{1}{2}\,(\bu-\bm{\mu})^{\rm T}\,\Sigma^{-1}\,(\bu-\bm{\mu})\,,\qquad \Sigma_{ij}=s^2\rho^{|i-j|}\,,
\end{equation}
with $\mu_i=0.5$, $s=0.03$ and $\rho=0.95$. This likelihood is unnormalised, and its evidence is
\begin{equation}
\ln Z=\frac{1}{2}\left(d\ln2\pi+\ln\det\Sigma\right).
\end{equation}
At $d=100$, the widths along the principal axes, given by the square roots of the eigenvalues of $\Sigma$, span a factor of 36.

\paragraph{Gaussian shell.} The Gaussian shell~\cite{Allanach:2008} is a standard benchmark for nested samplers~\cite{Feroz:2007kg,Feroz:2008xx}: its likelihood is concentrated in a thin spherical shell, a curved region that is difficult to enclose with simple shapes such as ellipsoids. We use a single shell centred at the centre of the hypercube,
\begin{equation}
\ln\Like=-\frac{(\varrho-r)^2}{2w^2}-\ln\!\left(w\sqrt{2\pi}\right),\qquad \varrho=\|\bu-\mathbf{c}\|\,,
\end{equation}
with $c_i=0.5$, $w=0.02$, and $r=0.2$ for $d=2$ or $r=0.3$ for $d=10$. Since the likelihood depends only on the radial distance from the centre, the evidence reduces to the one-dimensional integral
\begin{equation}
Z=\frac{2\pi^{d/2}}{\Gamma(d/2)}\int_0^{\infty}\varrho^{\,d-1}\,\Like(\varrho)\,{\rm d}\varrho\,,
\end{equation}
which we evaluate by quadrature.

\paragraph{Egg-box.} The egg-box likelihood~\cite{Feroz:2008xx} tests the ability to sample many separated modes of equal height. For a pair of parameters, it is
\begin{equation}
\ln\Like=\left[2+\cos\frac{x_1}{2}\,\cos\frac{x_2}{2}\right]^5,\qquad \mathbf{x}=10\pi\,\bu\,,
\end{equation}
with 18 maxima on $[0,10\pi]^2$, eight in the interior and ten on the boundary. For higher even dimensions, $\ln\Like$ is the sum of $d/2$ such terms, one for each pair of parameters. The number of maxima therefore grows as $18^{d/2}$, while the evidence factorises as $\ln Z=(d/2)\ln Z_2$, where $\ln Z_2=235.8559$ is the evidence for a single pair, computed on a $3000\times3000$ grid.

\paragraph{Gaussian mixtures.} Gaussian mixtures test whether the sampler recovers the relative posterior weights of separated modes, including when they differ in size, shape and weight. The likelihood is a normalised mixture of $M$ axis-aligned Gaussians,
\begin{equation}
\Like(\bu)=\sum_{k=1}^{M}\alpha_k\prod_{i=1}^{d}\frac{1}{\sqrt{2\pi}\,s_{ki}}\exp\!\left[-\frac{(u_i-\mu_{ki})^2}{2s_{ki}^2}\right],
\end{equation}
with $\sum_k \alpha_k=1$. For $M=4$ and 64, the centres $\mu_{ki}$ are drawn uniformly in $[0.3,0.7]$ and the widths $s_{ki}$ log-uniformly in $[0.03,0.08]$, independently for each mode and parameter. The weights are proportional to $10^{v_k}$, with $v_k$ uniform in $[-2,0]$, so that they span two orders of magnitude. The $M=8$ mixture, used at $d=10$, instead has equal weights, $s_{ki}=0.02$ and centres drawn uniformly in $[0.2,0.8]$. The evidence follows in closed form from the mass of each Gaussian inside the hypercube,
\begin{equation}
Z=\sum_{k=1}^{M}\alpha_k\prod_{i=1}^{d}\left[\Phi\!\left(\frac{1-\mu_{ki}}{s_{ki}}\right)-\Phi\!\left(-\frac{\mu_{ki}}{s_{ki}}\right)\right],
\end{equation}
where $\Phi$ is the cumulative distribution function of the standard normal distribution. The posterior weight of each mode is given by the corresponding term in the sum divided by $Z$.

\paragraph{Rosenbrock problems.} The Rosenbrock function~\cite{Rosenbrock:1960} is a classic optimisation benchmark, with a narrow, curved ridge. Its extension to $d$ dimensions~\cite{Goodman:2010dyf,Pagani:2022}, which we call the Rosenbrock chain, is also a standard hard test for samplers:
\begin{equation}
\ln\Like(\mathbf{x})=-\sum_{i=1}^{d-1}\left[(1-x_i)^2+100\,(x_{i+1}-x_i^2)^2\right].
\label{eq:chain}
\end{equation}
Its posterior is concentrated along the ridge $x_{i+1}\simeq x_i^2$, which couples each parameter to the next. The prior is uniform on $[-5,5]^2$ for the two-dimensional Rosenbrock function, on $[-4,4]^6$ for the six-dimensional chain, and on $[-3,3]^d$ otherwise. For $d=2$, the integral over $x_2$ is Gaussian, and the evidence on the prior box reduces to a one-dimensional integral, which we evaluate by quadrature.
No closed form is known for $d\geq3$~\cite{Pagani:2022}. However, since each term in Eq.~\eqref{eq:chain} couples only neighbouring parameters, the likelihood factorises into
\begin{equation}
T(x_i,x_{i+1})=\exp\left[-(1-x_i)^2-100\,(x_{i+1}-x_i^2)^2\right],
\end{equation}
and the evidence,
\begin{equation}
Z=\frac{1}{V}\int\prod_{i=1}^{d-1}T(x_i,x_{i+1})\,{\rm d}x_1\cdots{\rm d}x_d\,,
\end{equation}
where $V$ is the volume of the prior box, can be computed using the transfer-matrix method of statistical mechanics~\cite{Baxter:1982}, after discretising each parameter on a grid. We evaluate the matrix products with rescaling to avoid underflow; the corresponding forward and backward products also give the marginal distribution of each parameter. With 3000 grid points, doubling the resolution changes $\ln Z$ by less than $10^{-8}$, while at $d=2$ and $ d=3$ the results agree with direct numerical integration to better than $10^{-6}$. At $d=100$, $\ln Z_{\rm true}=-417.0125$.

\section{Posterior distances and their reference}
\label{app:metrics}

\noindent To compare two distributions $p$ and $q$, we use the JS distance~\cite{Lin:1991,Endres:2003}, defined as the square root of the JS divergence,
\begin{equation}
\DJS^2(p,q)=\frac12\,{\rm KL}(p\,\|\,m)+\frac12\,{\rm KL}(q\,\|\,m)\,,
\label{eq:js}
\end{equation}
where $m=(p+q)/2$ and ${\rm KL}(p\,\|\,q)\equiv\int p(x)\log_2[p(x)/q(x)]\,{\rm d}x$ is the Kullback--Leibler (KL) divergence~\cite{Kullback:1951}.
$\DJS$ ranges from 0, for identical distributions, to 1, for distributions that do not overlap. We prefer it to the KL divergence between the exact and estimated distributions, which is dominated by regions where the estimated density is close to zero. If a sparsely populated tail contains no samples, the KL divergence can become large even for samples drawn from the exact posterior, making it difficult to distinguish a good sampler from a poor one. The JS distance remains finite in this case, since both distributions are compared with their average $m$. For small differences, it is proportional to the Hellinger distance~\cite{Hellinger:1909}, $H^2(p,q)=\frac12\int(\sqrt{p}-\sqrt{q})^2{\rm d}x$. In all our tests, the two metrics give the same verdict, with ratios to their respective references agreeing within a few per cent near one.

We apply Eq.~\eqref{eq:js} to low-dimensional distributions. For most problems, we compute $\DJS$ for each one-dimensional marginal and take the median over parameters. For the egg-box, we instead use the two-dimensional distribution of each parameter pair, while for the mixtures we compare the posterior probabilities of the individual modes, forming a discrete distribution with one entry per mode.

\nestde\ returns weighted dead points, Eq.~\eqref{eq:weights}, from which we estimate these distributions in two steps: first, we resample the dead points into equally weighted points, so that points with large weights may appear more than once; then, we estimate the density of the resampled points. For the results of Sec.~\ref{sec:default_sett}, we resample $2\times10^4$ points and use histograms: 50 bins spanning the 0.05\%--99.95\% quantiles for the one-dimensional marginals, $40\times40$ bins for the egg-box parameter pairs, and the fraction of points in each mode for the mixtures. For the 100-dimensional Rosenbrock chain, whose marginals are shown individually in Fig.~\ref{fig:rosenbrock}(b), we instead resample 5000 points and use a Gaussian kernel density estimate (KDE)~\cite{Silverman:1986} with a standard deviation of 0.01 in the physical coordinates $x_i\in[-3,3]$, which gives a smoother estimate from fewer points. The exact distributions are obtained from independent draws from the exact posterior, referred to as \emph{exact samples}, which we can generate without a sampler for all our problems. For the Rosenbrock chain, the exact marginals are also available directly from the transfer matrix (Appendix~\ref{app:problems}).

Both resampling and density estimation introduce noise, so that $\DJS>0$ even for a perfect sampler. To quantify this contribution, we apply the same procedure to exact samples. For each run, we draw as many independent exact samples as there are distinct points in its resampled set, and assign them the same multiplicities. We then estimate the density in the same way and compute its distance from the exact distribution. Repeating this procedure 20 times gives the median and the 5--95\% range of the reference distance $\DJSref$. Reproducing the multiplicities is important: a reference built from exact samples without repetitions would be lower by about 7\% for the KDE of Fig.~\ref{fig:rosenbrock}(b) and by 15--75\% for the histograms of Sec.~\ref{sec:default_sett}, where the resampled set contains as few as $2\times10^3$ distinct points. This would make even a perfect sampler appear less accurate than it actually is.

For the mode weights, there is an additional source of noise that is intrinsic to NS and not included in $\DJSref$: with a finite number of live points, the population of each mode fluctuates during the run, leading to fluctuations in the estimated weights. To separate this effect from errors introduced by the moves, we compare \nestde\ with an ideal nested sampler using the same $N$, $K$ and stopping criterion, in which every new point is an exact independent draw from the prior above the threshold. This gives the smallest error achievable with these settings. Up to $d=5$, \nestde\ is as accurate as the ideal sampler. At $d=10$, the ideal sampler still recovers the mode weights, with $\DJS/\DJSref\simeq1$, whereas \nestde\ does not. The discrepancy therefore comes from the moves, which fail to maintain the correct relative populations of the modes, rather than from the finite number of live points. It is reduced by taking more steps per new point (Sec.~\ref{sec:beyond}).

\section{Comparison with other samplers} 
\label{app:comparison}

\begin{table*}[tp]
\caption{Comparison of the GPU samplers on the NVIDIA RTX PRO 500 Blackwell GPU, each with its recommended settings: NS-AW with $\nacc=60$ accepted steps per new point and \texttt{NSS} with $p=d$ slice steps per new point. Seeds: ten; five on the correlated Gaussian, except for \nestde\ at $d=10$ (ten); 40 for \nestde\ on the egg-box and the chain. $\Delta\ln Z$: mean evidence bias; $\sigma_{\ln Z}$: mean reported error; $\DJS/\DJSref$: median posterior distance relative to its reference; $n_{\mathcal L}$: likelihood evaluations, including those of proposals outside the unit hypercube; $t$: median wall time, excluding compilation and start-up.}
\label{tab:comparison_gpu}
\begin{ruledtabular}
\begin{tabular}{llccccc}
Problem & Sampler & $\Delta\ln Z$ & $\sigma_{\ln Z}$ & $\DJS/\DJSref$ & $n_{\mathcal L}$ & $t$ [s] \\
\hline
Correlated Gaussian, $d=10$ & \nestde & $+0.07$ & 0.30 & 0.95 & $6.7\times10^{5}$ & 0.17 \\
 & NS-AW & $+0.10$ & 0.31 & 0.98 & $4.6\times10^{6}$ & 2.49 \\
 & \texttt{NSS} & $+0.02$ & 0.31 & 1.04 & $6.6\times10^{5}$ & 0.27 \\
\hline
Correlated Gaussian, $d=50$ & \nestde & $+0.26$ & 0.49 & 0.98 & $1.9\times10^{7}$ & 5.18 \\
 & NS-AW & $+1.13$ & 0.47 & 0.97 & $5.9\times10^{7}$ & 22.8 \\
 & \texttt{NSS} & $+2.96$ & 0.47 & 0.95 & $3.0\times10^{7}$ & 15.9 \\
\hline
Correlated Gaussian, $d=100$ & \nestde & $+0.53$ & 0.49 & 0.98 & $1.5\times10^{8}$ & 73.3 \\
 & NS-AW & $+9.34$ & 0.47 & 1.03 & $2.4\times10^{8}$ & 84.9 \\
 & \texttt{NSS} & $+8.40$ & 0.48 & 0.98 & $2.4\times10^{8}$ & 268 \\
\hline
Gaussian shell, $d=10$ & \nestde & $-0.02$ & 0.17 & 1.02 & $2.4\times10^{5}$ & 0.07 \\
 & NS-AW & $+0.03$ & 0.17 & 1.00 & $2.0\times10^{6}$ & 1.21 \\
 & \texttt{NSS} & $+0.06$ & 0.17 & 1.05 & $2.4\times10^{5}$ & 0.10 \\
\hline
Egg-box, $d=2$ & \nestde & $-0.05$ & 0.13 & 1.47 & $1.8\times10^{5}$ & 0.03 \\
 & NS-AW & $-0.04$ & 0.14 & 1.08 & $1.6\times10^{6}$ & 0.86 \\
 & \texttt{NSS} & $-0.02$ & 0.13 & 3.63 & $6.0\times10^{4}$ & 0.02 \\
\hline
64-mode mixture, $d=10$ & \nestde & $+0.02$ & 0.19 & 4.98 & $3.4\times10^{5}$ & 0.15 \\
 & NS-AW & $+0.01$ & 0.19 & 1.65 & $6.5\times10^{6}$ & 4.63 \\
 & \texttt{NSS} & $+0.06$ & 0.19 & 5.24 & $3.3\times10^{5}$ & 0.27 \\
\hline
Rosenbrock chain, $d=10$ & \nestde & $-0.59$ & 0.30 & 7.60 & $6.9\times10^{5}$ & 0.16 \\
 & NS-AW & $-0.00$ & 0.30 & 1.18 & $8.1\times10^{6}$ & 5.14 \\
 & \texttt{NSS} & $-0.08$ & 0.30 & 8.78 & $6.5\times10^{5}$ & 0.30 \\
\end{tabular}
\end{ruledtabular}
\end{table*}

\begin{table*}[tp]
\caption{As Table~\ref{tab:comparison_gpu}, for the CPU samplers on the Intel Core Ultra 7 255H CPU of Sec.~\ref{sec:default_sett}, with \texttt{bilby} at its default $\nacc=60$. \nestde\ uses ten seeds, 40 on the egg-box and the chain and three at $d=100$; the other samplers use three seeds, and \texttt{bilby} five on the ten-dimensional correlated Gaussian. \nestde\ uses on average about four cores, the other samplers one core each; the time of \nestde\ excludes the one-off \texttt{JAX} compilation, and $t$ is the mean over seeds. At $d=100$, only \nestde\ was run on the CPU.}
\label{tab:comparison_cpu}
\begin{ruledtabular}
\begin{tabular}{llccccc}
Problem & Sampler & $\Delta\ln Z$ & $\sigma_{\ln Z}$ & $\DJS/\DJSref$ & $n_{\mathcal L}$ & $t$ [s] \\
\hline
Correlated Gaussian, $d=10$ & \nestde & $+0.05$ & 0.30 & 0.95 & $6.7\times10^{5}$ & 0.61 \\
 & \texttt{dynesty} & $-0.03$ & 0.25 & 0.92 & $5.4\times10^{5}$ & 6.41 \\
 & \texttt{UltraNest} & $+0.02$ & 0.15 & 0.98 & $4.4\times10^{5}$ & 457 \\
 & \texttt{PolyChord} & $-0.07$ & 0.25 & 0.95 & $4.1\times10^{6}$ & 17.3 \\
 & \texttt{bilby} & $+0.11$ & 0.37 & 0.92 & $4.8\times10^{6}$ & 357 \\
\hline
Correlated Gaussian, $d=50$ & \nestde & $+0.21$ & 0.48 & 0.98 & $1.9\times10^{7}$ & 35.3 \\
 & \texttt{dynesty} & $+2.22$ & 0.40 & 1.04 & $4.8\times10^{7}$ & 332 \\
 & \texttt{UltraNest} & \multicolumn{5}{c}{timeout ($>30$~min)} \\
 & \texttt{PolyChord} & $+0.35$ & 0.40 & 0.97 & $1.9\times10^{8}$ & 1313 \\
 & \texttt{bilby} & \multicolumn{5}{c}{timeout ($>30$~min)} \\
\hline
Correlated Gaussian, $d=100$ & \nestde & $+0.50$ & 0.50 & 1.00 & $1.5\times10^{8}$ & 376 \\
\hline
Gaussian shell, $d=10$ & \nestde & $-0.02$ & 0.17 & 1.02 & $2.4\times10^{5}$ & 0.23 \\
 & \texttt{dynesty} & $+0.01$ & 0.14 & 1.09 & $1.6\times10^{5}$ & 2.04 \\
 & \texttt{UltraNest} & $+0.04$ & 0.12 & 0.98 & $1.6\times10^{5}$ & 37.0 \\
 & \texttt{PolyChord} & $-0.00$ & 0.14 & 1.01 & $1.4\times10^{6}$ & 5.97 \\
 & \texttt{bilby} & $+0.05$ & 0.17 & 1.01 & $2.6\times10^{6}$ & 163 \\
\hline
Egg-box, $d=2$ & \nestde & $-0.05$ & 0.13 & 1.48 & $1.8\times10^{5}$ & 0.17 \\
 & \texttt{dynesty} & $-0.04$ & 0.11 & 1.01 & $7.7\times10^{4}$ & 9.84 \\
 & \texttt{UltraNest} & $-0.01$ & 0.12 & 1.07 & $2.5\times10^{5}$ & 18.4 \\
 & \texttt{PolyChord} & $+0.38$ & 0.11 & 2.17 & $2.0\times10^{5}$ & 1.45 \\
 & \texttt{bilby} & $-0.06$ & 0.14 & 1.03 & $6.4\times10^{5}$ & 55.6 \\
\hline
64-mode mixture, $d=10$ & \nestde & $+0.02$ & 0.19 & 4.93 & $3.4\times10^{5}$ & 0.60 \\
 & \texttt{dynesty} & $-0.04$ & 0.16 & 6.40 & $2.8\times10^{5}$ & 16.4 \\
 & \texttt{UltraNest} & \multicolumn{5}{c}{timeout ($>30$~min)} \\
 & \texttt{PolyChord} & $+0.09$ & 0.16 & 4.04 & $2.0\times10^{6}$ & 90.5 \\
 & \texttt{bilby} & $-0.02$ & 0.28 & 1.34 & $7.8\times10^{6}$ & 1012 \\
\hline
Rosenbrock chain, $d=10$ & \nestde & $-0.58$ & 0.30 & 7.66 & $6.9\times10^{5}$ & 0.68 \\
 & \texttt{dynesty} & $+0.21$ & 0.25 & 7.10 & $5.6\times10^{5}$ & 7.52 \\
 & \texttt{UltraNest} & \multicolumn{5}{c}{timeout ($>30$~min)} \\
 & \texttt{PolyChord} & $+0.34$ & 0.34 & 3.44 & $4.5\times10^{6}$ & 27.0 \\
 & \texttt{bilby} & $+0.12$ & 0.39 & 1.07 & $1.1\times10^{7}$ & 634 \\
\end{tabular}
\end{ruledtabular}
\end{table*}

\noindent Tables~\ref{tab:comparison_gpu} and~\ref{tab:comparison_cpu} list the results of the comparison of Sec.~\ref{sec:default_sett} for each problem and sampler, on the GPU and on the CPU, respectively. All the samplers use the same likelihoods\footnote{The CPU samplers use \texttt{NumPy} versions of the likelihoods, which agree with the \texttt{JAX} ones to within $10^{-13}$.} and the values of $N$ and $\Delta_{\ln Z}$ of Eq.~\eqref{eq:defaults}: a run ends when the evidence still contained in the live points could change $\ln Z$ by less than $\Delta_{\ln Z}$. Runs longer than 30 minutes are stopped. Otherwise, each sampler uses its recommended settings:
\begin{itemize}
\item \nestde\ (\texttt{nestde} 1.0.0, \texttt{JAX} 0.11.2): the default settings of Eq.~\eqref{eq:defaults}, on the GPU and on the CPU;
\item \texttt{dynesty} (3.2.0): the static sampler with its default multi-ellipsoid bounds and automatic choice of the sampling method, i.e., uniform sampling within the bounds at $d=2$, random walks at $d=10$ and slice sampling at $d=50$;
\item \texttt{UltraNest} (4.6.3): its default region-based sampling up to $d=10$ and, above, the slice sampler recommended in its documentation, with $2d$ steps; unlike the other samplers, \texttt{UltraNest} adds live points beyond $N$ during the run to reach the requested precision of the evidence;
\item \texttt{PolyChord} (\texttt{pypolychord} 1.22.3): its default settings, with $5d$ slice-sampling repeats per new point and clustering;
\item \texttt{bilby} (2.8.2, with \texttt{dynesty} 3.1.0): the acceptance walk with its default target of $\nacc=60$ accepted steps per new point and one point replaced per iteration, on the problems with $d\leq50$; its stopping criterion, based on the maximum likelihood of the live points, is replaced by the one above;
\item \texttt{NSS} (\texttt{blackjax} 1.6.2): $N/2$ points replaced per iteration, as in \nestde, and $p=d$ slice-sampling steps per new point, the default of Ref.~\cite{Yallup:2026wnr};
\item NS-AW (\texttt{blackjax\_ns\_gw}, commit 74b6609): the GPU implementation of the acceptance walk of Ref.~\cite{Prathaban:2025qgg}, with $N/2$ points replaced per iteration and the same $\nacc=60$ as \texttt{bilby}, with which it agrees in $\ln Z$, posterior and number of steps per new point.
\end{itemize}
With these settings, the CPU samplers recover the evidence and the posterior of the correlated Gaussian whenever they finish within 30~minutes, except for the evidence of \texttt{dynesty} at $d=50$. On the GPU, \texttt{NSS} overestimates the evidence of the correlated Gaussian from $d=50$, and NS-AW at $d=100$, while their posteriors look correct. On the low-dimensional multimodal and curved targets, NS-AW recovers four posteriors that \nestde\ misses with its default settings: those of the six-dimensional Rosenbrock chain, the eight-mode mixture, the egg-box at $d=10$ and the ten-dimensional chain, but with ten to ninety times more likelihood evaluations; at equal cost, the two samplers perform comparably (Appendix~\ref{app:aw}). On the egg-box at $d=10$, however, the acceptance walk overestimates the evidence by about three times its reported error on the CPU and five times on the GPU, whereas \nestde\ recovers it.

The four CPU samplers run in a single process and use one core each, without the parallelisation that each of them supports, while \nestde\ on the CPU uses on average about four of the 16 cores through the thread pools of \texttt{JAX}. Even so, \nestde\ on the CPU is faster than the four CPU samplers on every problem, also in total CPU time, although it is three to seven times slower than on the GPU.

On a single core of the same CPU, and with the default settings of both samplers, \nestde\ takes about 300 to 2600 times less time per run than \texttt{bilby}, whose cost is dominated by the overhead of each likelihood call rather than by the likelihood itself.
This difference is therefore mostly due to the implementations; the algorithms themselves are compared at equal numbers of likelihood evaluations in Appendix~\ref{app:aw}.

\section{Comparison with the acceptance walk}
\label{app:aw}

\noindent The acceptance walk of \texttt{bilby}~\cite{Ashton:2018jfp,Romero-Shaw:2020owr} and its GPU implementation NS-AW~\cite{Prathaban:2025qgg} use the inner kernel closest to that of \nestde: both evolve each new point through a Markov chain with DE proposals built from the survivors, which are kept fixed during the chain. Table~\ref{tab:aw} lists how the two kernels differ. In this appendix, we discuss the consequences of these differences and compare the two samplers, together with \texttt{NSS}, when they use the same number of likelihood evaluations per new point.

\begin{figure*}[t]
\centering
\figfile{\textwidth}{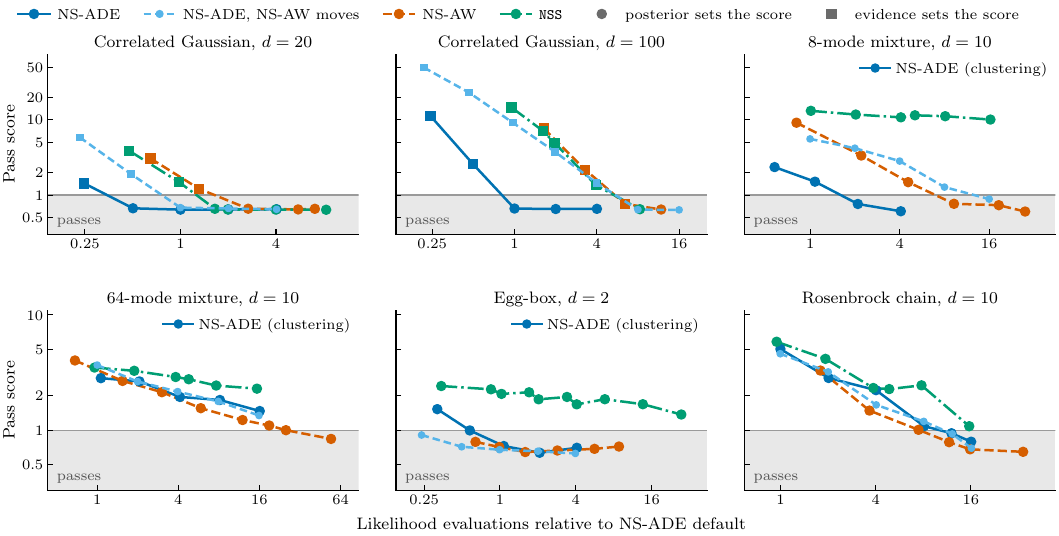}
\caption{Accuracy against cost for \nestde\ (blue), \nestde\ with the moves of NS-AW (light blue, dashed), NS-AW (orange) and \texttt{NSS} (green). The pass score is the larger of $|\Delta\ln Z|/(2.5\,\sigma_{\ln Z})$ and $(\DJS/\DJSref)/1.5$, so that a sampler meets both criteria of Sec.~\ref{sec:problems} when its score is at most one (grey band); circles (squares) mark settings for which the posterior (evidence) sets the score. The horizontal axis is the number of likelihood evaluations, including those of proposals outside the unit hypercube, relative to the default run of \nestde. Each line joins the budgets of one sampler described in the text, together with the recommended settings of NS-AW and \texttt{NSS}; on the mixtures and the egg-box, \nestde\ (blue) uses clustering. Ten seeds per point, 40 for \nestde\ with its default settings on the chain, and five for three points of the correlated Gaussian at $d=100$.}
\label{fig:comparison}
\end{figure*}

\begin{table}[t]
\caption{Differences between the inner kernels of NS-AW and \nestde. $C$ and $D$ are the two halves of the survivors (Sec.~\ref{sec:iteration}).}
\label{tab:aw}
\begin{ruledtabular}
\begin{tabular}{lll}
 & NS-AW & \nestde \\
\hline
Starting point & random survivor & random point of $C$ \\
Donors & all survivors & points of $D$ \\
Moved coordinates & all & subset, rate $\cross$ \\
Rate of $\gamma=1$ & 1/2 & $\pjump=0.1$ \\
Other steps & mean $2.38/\sqrt{2d}$ & Eq.~\eqref{eq:gamma_adaptive} \\
Adapted & walk length & $\gamma$ and $\cross$ \\
Steps per point & tuned to reach $\nacc$ & fixed, $\nsteps$ \\
\end{tabular}
\end{ruledtabular}
\end{table}

\smallskip
\textit{Starting points and donors.}
In NS-AW, each chain starts from a randomly selected survivor and draws its donors from the whole set of survivors, including its own starting point. The starting point is therefore not independent of the donor population, and the new points follow the constrained prior exactly only in the limit of long walks. In \nestde, the survivors are instead split at random into two halves: one provides the starting points for the new chains and the other the donors. This makes each starting point independent of the donor population, so the chains preserve the constrained prior at every step, however short the walk (Sec.~\ref{sec:iteration}).

This separation comes at the cost of smaller starting-point and donor populations. Consequently, if too few steps are taken, more new points may remain correlated with a common parent, while the smaller donor pool may provide a less representative set of differences. Nevertheless, in our runs the donor population remains large enough for the differences to capture the shape of the live-point distribution.

\smallskip
\textit{Matched budget.}
The recommended settings imply very different amounts of work per new point: NS-AW, for instance, aims at 60 accepted steps, several times the 50 steps of \nestde\ at low $d$. To compare the algorithms at equal cost, we scale the budget of every sampler by a common factor $b$, from 1/4 to 16: \nestde\ takes $b\,\nsteps$ steps per new point, NS-AW aims at $\nacc=b\,r$ accepted steps and \texttt{NSS} takes $b\,r$ slice steps, with $r\simeq\nsteps/5$. Each slice step costs about five evaluations (about nine on the egg-box), so that $b=1$ roughly matches the default of \nestde\ for \texttt{NSS}; NS-AW accepts between one proposal in six and one in twenty-five, so that at equal $b$ it uses more evaluations. For each sampler, we start from $b=1$ and change $b$ by factors of two until the score crosses our criterion. We also run NS-AW and \texttt{NSS} with their recommended settings and \texttt{NSS} with $p=5d$. These conversions are only approximate, as acceptance rates and slice costs vary with the target, so Fig.~\ref{fig:comparison} plots each run against the number of likelihood evaluations it actually made, for six representative problems, counting all proposals for every sampler, including those outside the unit hypercube. We compare numbers of evaluations rather than wall times, which also reflect the implementations, since NS-AW and \texttt{NSS} are built on the \texttt{blackjax} framework while \nestdecode\ is a standalone code; the number of evaluations is also the relevant cost for expensive likelihoods. On the multimodal problems, \nestde\ uses clustering, which the other two samplers do not offer.

\smallskip
\textit{Which differences matter.} To separate the effect of the moves from that of the rest of the algorithm, Fig.~\ref{fig:comparison} also shows \nestde\ with the moves of NS-AW: all coordinates move, and $\gamma$ follows the distribution of NS-AW (Table~\ref{tab:aw}), without adaptation, while the clone and donor halves and the fixed number of steps of \nestde\ are kept. The effect of the moves depends on the kind of target.

On the correlated Gaussian at $d\geq50$, NS-AW and \texttt{NSS} at the cost of \nestde\ overestimate the evidence by several to tens of standard deviations, while their posteriors look correct: the new points remain correlated with their parents. At $d=100$, \nestde\ with the moves of NS-AW follows almost the same curve as NS-AW and, like it, needs between four and eight times the default cost, against one for \nestde: the bias comes from the moves, not from the way the starting points, the donors and the walk length are chosen. At $d=20$, the moves account for part of the difference: \nestde\ passes at half its default cost, \nestde\ with the moves of NS-AW at the default cost, and NS-AW at two to three times that cost. Inserted one at a time in \nestde, each ingredient of these moves increases this bias, and \nestde\ with its own fixed moves also fails at $d=100$. What matters in many dimensions is therefore the adaptive choice of step size and crossover: by moving a few coordinates at a time, at a scale tuned to the accepted moves, \nestde\ keeps its proposals both long and likely to be accepted, so that each step carries a point further from its parent. NS-AW instead keeps a generic proposal and compensates for a low acceptance rate with longer walks, which requires more evaluations for the same decorrelation.

On low-dimensional multimodal targets, the main difference is the rate of jumps with $\gamma=1$, which move a point by the full difference between two live points and can thus carry it to another mode: NS-AW proposes them half of the time, \nestde\ one time in ten. With the moves of NS-AW, \nestde\ recovers the posterior of the two-dimensional egg-box at a quarter of its default cost, but in many dimensions most of these jumps are rejected and the evidence bias increases, so we keep $\pjump=0.1$. When the modes are few and well separated, clustering is more effective, since jumps between clusters target the other modes directly: with clustering, \nestde\ recovers the mode weights of the eight-mode mixture with less than half the evaluations of NS-AW, whereas with the moves of NS-AW it needs more than eight times its default cost. Clustering does not help when the modes overlap or greatly outnumber the live points, as for the egg-box at $d\geq10$. On the 64-mode mixture at $d=10$, no version of \nestde\ recovers the mode weights within 16 times its default cost, while NS-AW recovers them at several tens of times that cost.

On the ten-dimensional Rosenbrock chain, the three versions need similar numbers of evaluations, between eight and twelve times the default cost of \nestde, while \nestde\ takes about a third of the time of NS-AW, since each of its steps is cheaper.

Figure~\ref{fig:comparison} thus shows that the two samplers use the same kind of DE moves but spend their budget differently. \nestde\ adapts its proposal and takes a fixed number of steps, which sets the cost on correlated targets in many dimensions: with the moves of NS-AW, the same algorithm needs as many evaluations as NS-AW. NS-AW keeps a generic proposal and adapts the number of steps, and its frequent large jumps help on low-dimensional multimodal targets, for which \nestde\ offers clustering when the modes are few and well separated. On the curved chain, all versions need similar numbers of evaluations.

\bibliography{references}

\end{document}